\documentclass[11pt]{article}
\usepackage[a4paper,left=26mm,right=26mm,top=23mm,bottom=24mm]{geometry}
\usepackage[T1]{fontenc}
\usepackage{amsmath,amssymb,amsfonts,mathtools,amsthm}
\usepackage{txfonts}
\usepackage{booktabs,array,enumitem,microtype,mathrsfs,float,needspace}
\usepackage{fancyhdr}
\newcommand{\runningtitle}{Quadratic Hulls and the Ball--Pepe Conjecture}
\usepackage[numbers,sort&compress]{natbib}
\usepackage{url}
\usepackage[hidelinks,hypertexnames=false]{hyperref}
\hypersetup{bookmarksnumbered=true,
  pdfauthor={Yangcheng Li and Pingzhi Yuan},
  pdftitle={Quadratic Hulls of MDS Arcs and the Ball--Pepe Projection Conjecture},
  pdfkeywords={MDS codes, Schur squares, quadratic hulls, Ball--Pepe conjecture, rational normal curves, rational normal scrolls}}
\numberwithin{equation}{section}
\newtheorem{theorem}{Theorem}[section]
\newtheorem{proposition}[theorem]{Proposition}
\newtheorem{lemma}[theorem]{Lemma}
\newtheorem{corollary}[theorem]{Corollary}

\theoremstyle{remark}
\newtheorem{remark}[theorem]{Remark}
\newtheorem{example}[theorem]{Example}
\newcommand{\F}{\mathbb F}
\newcommand{\PP}{\mathbb P}

\newcommand{\rank}{\operatorname{rank}}

\newcommand{\Short}{\operatorname{Short}}

\newcommand{\HH}{\mathcal H}

\begin{document}
\title{Quadratic Hulls of MDS Arcs and the\\ Ball--Pepe Projection Conjecture}
\author{Yangcheng Li\thanks{Corresponding author. Email: \texttt{liyc@m.scnu.edu.cn}.}\quad
Pingzhi Yuan\thanks{Email: \texttt{yuanpz@scnu.edu.cn}.}\\[3pt]
\small School of Mathematical Sciences, South China Normal University\\
\small Guangzhou 510631, Guangdong, China}
\date{}
\maketitle
\begin{abstract}
	We classify the quadratic hulls of maximum-distance-separable
	(MDS) codes at the first Schur-square dimension above the
	classical minimum. For an $[n,k]$ MDS code with $k\geq5$,
	$n\geq2k+3$, and Schur-square dimension $2k$, the quadratic
	hull is geometrically reduced. Over the algebraic closure,
	it is a rational normal curve together with an isolated point
	or a secant or tangent line, or an integral degree-$k$ curve
	of arithmetic genus one. The integral case is characterized
	by square distance at least three, equivalently by containment,
	after finite scalar extension, in an algebraic-geometry code
	of genus at most one and dimension at most $k+1$.
	The proof combines diagonal operators with vector bundle
	splitting on a rational normal scroll. The length threshold
	is sharp.
	We disprove the Ball--Pepe projection conjecture in every
	dimension $k\geq5$ over sufficiently large finite fields of
	arbitrary characteristic, and establish an exact replacement:
	for quadratic rank at most $2k$ and $n\geq2k+3$, projections
	from all independent centers to $\mathbb P^3$ lie on two
	independent quadrics if and only if the hull is geometrically
	connected. A Hankel determinant detects failing centers,
	whose number among marked centers has the sharp lower bound
	$\binom{n-3}{k-5}$.
	For each $2\leq\gamma\leq k-3$, we construct two MDS codes
	with MDS squares of dimension $2k-1+\gamma$ whose quadratic
	hulls are reduced, connected, arithmetically Cohen--Macaulay,
	and have identical Hilbert functions, but differ in
	irreducibility. For sufficiently long codes, their
	Schur-power dimensions first differ in degree $\gamma+1$.
\end{abstract}


\section{Introduction}\label{sec:intro}
An \emph{arc} in $\operatorname{PG}(k-1,q)$ is a set of points such
that every $k$ of them span the space. Let $X$ be an arc of size $2k+3$,
where $k\ge5$, and let $U$ be the space of quadratic forms through $X$.
Write $V(U)$ for their common zero set in $\operatorname{PG}(k-1,q)$.
Ball and Pepe conjectured that if $\dim U\ge\binom{k-1}{2}-1$, the
projection of $V(U)$ to $\operatorname{PG}(3,q)$ from the span of
any $k-4$ independent points of $V(U)$ lies on two independent
quadrics~\cite[Conjecture~7]{BP}.

This conjecture is part of an inverse problem in discrete geometry
and coding theory: how much geometric structure is forced by a small
quadratic evaluation rank? We give a complete classification of the quadratic hulls of MDS arcs at
quadratic rank $2k$, one above the classical minimum $2k-1$, and show that
geometric disconnectedness is precisely the obstruction to the
Ball--Pepe projection property. The following explicit counterexample motivates
that classification.

\paragraph{A thirteen-point counterexample.}
Over $\F_{1009}$, let
\begin{equation}\label{eq:thirteen-points}
	X=\{[1:t:t^2:t^3:t^4]:1\le t\le12\}\cup\{P\}\subset\PP^4,
	\qquad P=[0:0:1:0:0].
\end{equation}
Any five curve points are independent by the Vandermonde determinant.
For a hyperplane $\ell=0$ through four curve points with parameters
$t_1,\ldots,t_4$, normalize $\ell$ so that
$\ell(1,t,t^2,t^3,t^4)=\prod_{i=1}^4(t-t_i)$.
The value $\ell(P)$ is the coefficient of $t^2$, namely
$\sum_{i<j}t_it_j$. This sum is a positive integer at most
$6\cdot12^2<1009$, so $\ell(P)\ne0$ in $\F_{1009}$. Thus $X$ is an arc.

On the twelve curve points, the quadratic monomials give the powers
$1,t,\ldots,t^8$. These are independent on twelve distinct parameters,
so the quadratic rank is nine. The quadric $x_0x_4-x_2^2$ vanishes on
the curve points and is nonzero at $P$, so adjoining $P$ raises
the rank to ten.

Projection from $P$ drops the $x_2$-coordinate, giving the points
$[1:t:t^3:t^4]$. Their quadratic monomials again give precisely the
powers $1,t,\ldots,t^8$. Hence $z_0z_3-z_1z_2=0$ is their unique
quadric up to scalar. Since these points belong to the projection
of $V(U)$, that projection has at most one independent quadratic
equation, contrary to the conjecture.

\paragraph{Codes and quadratic hulls.}
Let $C\subseteq\F_q^n$ be an $[n,k]$ linear code with $k\ge5$ and
generator matrix $G=(g_1,\ldots,g_n)$. The code is
maximum-distance-separable (MDS) if $d(C)=n-k+1$, equivalently if
every $k$ columns of $G$ are independent. In this case the points
$x_i=[g_i]$ form an arc $X=(x_1,\ldots,x_n)$ in $\PP^{k-1}(\F_q)$.
We also use $X$ for the underlying set. Conversely, choosing vector
representatives of the points of an arc gives an MDS generator matrix.

The \emph{Schur square} $D=C^{\star2}$ is the span of all coordinatewise
products of pairs of codewords. Rescaling a column of $G$ rescales the
corresponding coordinate of $D$ by the square of the same scalar.
Thus $\dim D$ and $d(D)$ depend only on the arc.

For a projective subscheme $Y$, write $I(Y)$ for its saturated
homogeneous ideal, $I_s(Y)$ for its degree-$s$ part, and $h_Y(s)$ for
its Hilbert function in degree $s$. Evaluating the quadratic monomials
at the columns of $G$ gives the pairwise products of the rows of $G$,
which span $D$. Hence
\begin{equation}\label{eq:intro-square}
	h_X(2)=\dim D,\qquad
	\dim I_2(X)=\binom{k+1}{2}-\dim D.
\end{equation}
The \emph{quadratic hull} $\HH(X)=V(I_2(X))$ is the closed subscheme
cut out by all quadrics through $X$~\cite{Rand}. Its $\F_q$-rational
points form the set $V(U)$ in the Ball--Pepe conjecture, whose
hypothesis is
\begin{equation}\label{eq:ball-bound}
	n=2k+3,\qquad h_X(2)\le2k.
\end{equation}
For $n\ge2k+1$, the quadratic rank is at least $2k-1$. By Castelnuovo's
lemma~\cite[Theorem~6]{BP}, equality holds exactly when $X$ lies on a
rational normal curve. Over the algebraic closure, this is the
generalized Reed--Solomon (GRS) case. More generally, write
\[
  \dim C^{\star2}=2k-1+\gamma.
\]
The integer $\gamma$ measures the excess over the minimum quadratic
rank in the range considered here. In the small-square range
$0<\gamma\le k-3$, Couvreur~\cite[Questions~1 and~2]{Couvreur} asks
whether an indecomposable square can occur for a code not contained
in an algebraic-geometry (AG) code of genus at most $\gamma$, and
what conditions ensure that its quadratic hull is reduced and
irreducible. Here indecomposable means that the code is not a direct
sum of two nonzero subcodes on disjoint coordinate supports. We study
these questions for long MDS codes, with a complete rigidity theorem
for $\gamma=1$ and recognition obstructions for higher ranks.

Let $K=\overline{\F}_q$ and write $\HH(X)_K$ for the hull over $K$.
The hull is geometrically integral if $\HH(X)_K$ is reduced and
irreducible. Evaluation ranks and code minimum distances are
preserved under scalar extension.

An \emph{independent center} consists of $k-4$ points of $\HH(X)_K$
spanning a $(k-5)$-plane $\Lambda$. We study the reduced closure in
$\PP^3_K$ of the image of $\HH(X)_K\setminus\Lambda$ under projection.
When $\Lambda$ is defined over $\F_q$, the same failure criterion
applies to the projected rational points
(Theorem~\ref{th:BP-complete-obstruction}).

\paragraph{Main results.}
Our first result extends the minimum-rank rigidity of Castelnuovo's
lemma by one dimension. Rather than assuming that a curve exists, it
determines the entire scheme cut out by the quadratic relations of an
arc. Put $\delta=d(C^{\star2})$. The condition $\delta\ge3$ says exactly
that deleting any two marked points preserves the quadratic rank.

\begin{theorem}\label{th:inverse}
Let $C$ be an $[n,k]$ MDS code over $\F_q$ with $k\ge5$,
$n\ge2k+3$, and $\dim C^{\star2}=2k$. Write $\delta=d(C^{\star2})$.
Then $\HH(X)$ is geometrically reduced, and exactly one of the
following types occurs over $K$:
\begin{enumerate}[label=\textup{(\alph*)}]
\item $\HH(X)_K=R\sqcup\{P\}$, where $R$ is a rational normal curve
and $P$ is an isolated point. In this case $\delta=1$.
\item $\HH(X)_K=R\cup L$, where $R$ is a rational normal curve and $L$
is a secant or tangent line of $R$ meeting it in a scheme of length two.
In this case $\delta\in\{1,2\}$.
\item $\HH(X)_K$ is a linearly normal integral curve of degree $k$
and arithmetic genus one. In this case
$\delta\in\{n-2k,n-2k+1\}$.
\end{enumerate}
In particular, the following conditions are equivalent:
\begin{enumerate}[label=\textup{(\roman*)}]
\item $d(C^{\star2})\ge3$;
\item $\HH(X)_K$ is integral;
\item $X$ lies on a linearly normal integral curve $E\subset\PP^{k-1}_K$
of degree $k$ and arithmetic genus one.
\end{enumerate}
When these conditions hold, $\HH(X)_K=E$ as schemes; thus $E$ is unique
and descends to $\F_q$. The threshold $n\ge2k+3$ is sharp, even if the
Schur square is MDS.
\end{theorem}

Here linearly normal means that every section of $\mathcal O_E(1)$
is the restriction of an ambient linear form. Table~\ref{tab:quadratic-hulls}
summarizes the classification, including the classical minimum-rank
case. Every listed geometric type is realizable in every characteristic
(Proposition~\ref{prop:realization}). Thus, in the first non-GRS stratum, the only possible
square distances are $1$, $2$, $n-2k$, and $n-2k+1$.
In particular, a distance gap occurs whenever $n\geq2k+4$.

Theorem~\ref{th:inverse} also gives a sharp AG-code recognition
criterion (Corollary~\ref{cor:ag-recognition}): after finite scalar
extension, $\delta\ge3$ is equivalent to containment in a genus-at-most-one
AG code of defining degree less than $n/2$, or, equivalently, of
dimension at most $k+1$. In the affirmative case the defining degree
can be $k$. Over the original field the additional requirement is
that the marked points admit rational lifts to the normalization.
This answers a bounded-degree (equivalently, bounded-dimension)
version of Couvreur's Question~1 for long MDS codes at $\gamma=1$.
It also shows why indecomposability alone is insufficient for
Question~2: the line type can have $\delta=2$.

\begin{table}[H]
	\centering
	\small
	\begin{tabular}{@{}cclc@{}}
		\toprule
		$h_X(2)$ & $d(C^{\star2})$ & Geometric quadratic hull & Connected? \\
		\midrule
		$2k-1$ & $n-2k+2$ & Rational normal curve $R$ & Yes \\
		$2k$ & $1$ & $R\sqcup\{P\}$, $P$ an isolated point & No \\
		$2k$ & $1$ or $2$ & $R\cup L$, $L$ a secant or tangent line to $R$ & Yes \\
		$2k$ & $n-2k$ or $n-2k+1$ & Integral genus-one curve of degree $k$ & Yes \\
		\bottomrule
	\end{tabular}
	\caption{Geometric quadratic hulls of arcs with $n\ge2k+3$
		and $h_X(2)\le2k$.}
	\label{tab:quadratic-hulls}
\end{table}

The classification yields a connectedness criterion, with a sharp
count of failing centers and a purely coding-theoretic formulation.
For a set of coordinates $S$, $\Short_S(C)$ denotes the code obtained
by restricting to words zero on $S$ and deleting those coordinates.

\begin{theorem}\label{th:BP-main}
Let $X\subset\PP^{k-1}(\F_q)$ be an arc of $n\ge2k+3$ points,
with $k\ge5$ and $h_X(2)\le2k$. The following conditions are equivalent:
\begin{enumerate}[label=\textup{(\roman*)}]
\item The geometric quadratic hull $\HH(X)_K$ is connected.
\item Projection of $\HH(X)_K$ from every independent center lies on
at least two independent quadrics in $\PP^3_K$.
\item Projection of $X$ from every center spanned by $k-4$ marked
points lies on at least two independent quadrics.
\item For the MDS code $C$ of $X$, every shortening $\Short_S(C)$
at a set $S$ of $k-4$ coordinates satisfies
$\dim(\Short_S(C)^{\star2})\le8$.
\end{enumerate}
If the conditions fail, at least $\binom{n-3}{k-5}$ distinct failing
centers are spanned by marked points; equivalently, at least that
many sets $S$ give $\dim(\Short_S(C)^{\star2})=9$. This lower bound is sharp for
all $k,n$ as above, over every sufficiently large finite field,
in arbitrary characteristic. The geometric and finite-field statements agree
for centers defined over $\F_q$.
\end{theorem}

Theorem~\ref{th:BP-complete-obstruction} identifies each failing center
by a $3\times3$ Hankel determinant, and Proposition~\ref{prop:isolated-centers}
proves the sharp count and its equality criterion. In particular,
Proposition~\ref{prop:BP-counterexample} gives counterexamples for
every $k\ge5$ over all sufficiently large finite fields. Theorem~\ref{th:BP-main}
applies beyond the original length $2k+3$.

Our third result shows that the genus-one recognition theorem is
specific to the first non-GRS stratum. At every higher rank in the
small-square range, even the strongest possible square-distance
condition, combined with the entire Hilbert function of
the hull, fails to determine geometric integrality.

\begin{theorem}\label{th:higher-main}
For every $k\ge5$, $2\le\gamma\le k-3$, $n>2(k+\gamma-1)$, and
prescribed characteristic, there exist two $[n,k]$ MDS codes $C_1,C_2$
over a common finite field whose Schur squares are both
$[n,2k-1+\gamma]$ MDS codes. Their quadratic hulls are geometrically reduced, connected,
and arithmetically Cohen--Macaulay, with saturated homogeneous
ideals generated by quadrics, degree $k+\gamma-1$,
arithmetic genus $\gamma$, and identical Hilbert functions. Nevertheless, the hull of $C_1$ is smooth
and geometrically integral, while that of $C_2$ is the union of a
smooth rational curve $T$ and a tangent line $L$ meeting in length
$\gamma+1$.

For the second construction, the degree-$s$ equations of $T$ and
$T\cup L$ coincide for $1\le s\le\gamma$. A single additional equation
of degree $\gamma+1$ removes $L$ scheme-theoretically, and no smaller
degree suffices. If $n>(\gamma+1)(k+\gamma-1)$, then the constructed
codes satisfy
\[
\dim C_1^{\star s}=\dim C_2^{\star s}\quad(1\le s\le\gamma),\qquad
\dim C_1^{\star(\gamma+1)}=\dim C_2^{\star(\gamma+1)}+1.
\]
\end{theorem}

Theorem~\ref{th:higher-main} is proved in Section~\ref{sec:sharp-higher}.
The examples distinguish the geometry of the quadratic hull from the
geometry of a curve supporting the original code: the reducible-hull
code is itself a subcode of a GRS code. Thus the obstruction concerns
recovery of a curve from low-degree equations, not nonexistence of an
AG representation without a degree bound.

\paragraph{Relation to previous work.}
\emph{Higher Castelnuovo theory.}
For sets of at least $2k+3$ points in $\PP^{k-1}$ in uniform position
with quadratic rank $2k$, the classical Fano--Harris result gives a
degree-$k$ genus-one curve~\cite[pp.~188--189]{EGH}. Ball and Pepe
explicitly discuss uniform position in degree two in connection with
their conjecture~\cite[Conjecture~7]{BP}. At rank $2k$, uniform
position in degree two is equivalent to $C^{\star2}$ being MDS:
every $2k$-subset must impose $2k$ independent conditions, and this
also forces the ranks of smaller and larger subsets. It requires
$d(C^{\star2})=n-2k+1$. Theorem~\ref{th:inverse} strictly weakens
this hypothesis to $d(C^{\star2})\ge3$, admits square distance
$n-2k$, and classifies all lower-distance configurations. In
particular, at $n=2k+3$ the distance threshold drops from four to
three. Example~\ref{ex:cuspidal-up} realizes this boundary with a
configuration that is not in uniform position in degree two, and
Proposition~\ref{prop:length-sharp} shows that the length threshold
cannot be decreased. The classification is scheme-theoretic and
valid in arbitrary characteristic. While Eisenbud and Harris use rational normal scrolls to recover
curves from quadratic relations~\cite[Propositions~(3.19)--(3.20)]{EHHarrisChapter},
our approach derives the scroll directly from the dual of the Schur
square and identifies the quadratic hull through the splitting of
an evaluation kernel on the ruling base.

\emph{Small Schur squares and AG-code recognition.}
Mirandola and Z\'emor studied equality in the product Singleton bound
for code products~\cite{MZ}. Bachoc, Couvreur and Z\'emor classified
$\dim S^2=2\dim S$ for subspaces of a function field~\cite{BCZ};
Couvreur and Z\'emor extended the function-field approach to
$\dim S^2\le3\dim S-4$~\cite{CZ}. Here the starting point is a finite
MDS configuration, not a subspace of a function field or a known
curve. For a given smooth AG representation with defining divisor of
degree at least $2g+2$ and less than $n/2$, M\'arquez-Corbella,
Mart\'inez-Moro and Pellikaan recover the embedded curve from the
code~\cite[Theorem~2]{MCMP}. In contrast, Theorem~\ref{th:inverse}
infers the existence and uniqueness of the integral genus-one model
from the square rank and distance alone.

For Couvreur's Question~1~\cite{Couvreur}, the degree or dimension
bound in Corollary~\ref{cor:ag-recognition} is essential: without it,
containment can be vacuous (see the discussion after that corollary).
The geometric classification settles Question~2 for long MDS codes
at $\gamma=1$. In contrast to Couvreur's non-MDS plane--line
example~\cite[Example~14]{Couvreur}, our distance-two examples show that
indecomposability fails to ensure integrality even in the MDS class.
Theorem~\ref{th:higher-main} shows that at all higher ranks in the
small-square range, even an MDS square and the full Hilbert function
of the hull do not ensure integrality; these examples are not
noncontainment examples for the unrestricted Question~1.

\emph{Finite geometry and sharp projection obstructions.}
Ball and Pepe reported a related projection failure for the $11$-point
Glynn track over $\F_9$~\cite[Section~3.1]{BP}; for $k=5$ their
conjecture requires $13$ points. Theorem~\ref{th:BP-main} treats the
original threshold and every larger length, and gives a sharp
quantitative obstruction rather than a counterexample alone. The
center-by-center analysis in Theorem~\ref{th:BP-complete-obstruction}
and Proposition~\ref{prop:isolated-centers} reduces the exceptional
projections to the rank of a quartic catalecticant and the count of
marked roots of cubic annihilators. This connects the finite-geometric
problem to an explicit rank test and an extremal counting problem.

\paragraph{Organization.}
Section~\ref{sec:inverse-prelim} proves the hull classification and
the AG-recognition criterion. Section~\ref{sec:projection} resolves
the projection question. Section~\ref{sec:sharp-higher} proves the
higher-rank obstruction, and Section~\ref{sec:examples} establishes
realizability and the sharp length threshold.

\section{Recovering a genus-one curve from quadratic relations}\label{sec:inverse-prelim}
We first classify the hulls when $h_X(2)=2k$ and $d(C^{\star2})\le2$, using only
Castelnuovo's lemma and the quadrics of a rational normal curve. For
$d(C^{\star2})\ge3$, the proof has three main steps. Proposition~\ref{prop:extraction}
places an arc of length $2k+3$ on a rational normal scroll. This is a
ruled surface swept out by lines parametrized by $\PP^1$; the scroll
may be a cone. Theorem~\ref{th:scroll-all} forces the evaluation kernel
on its ruling base to have a unique nonnegative summand. Its associated
divisor gives the whole quadratic hull via Lemma~\ref{lem:scroll-acm}.
Puncturing then gives Theorem~\ref{th:inverse} for every $n\ge2k+3$;
Corollary~\ref{cor:all-length} determines the possible square distances.

\subsection{Quadratic evaluation and rational normal curves}
\begin{lemma}\label{lem:quadratic-separation}
Let $X\subset\PP^{k-1}$ be an arc with at least $k$ points.
Any subset of at most $2k-1$ points imposes independent conditions on
quadrics. In particular, if $C$ is the code of $X$, every nonzero word
of $(C^{\star2})^\perp$ has weight at least $2k$.
If $k\ge5$ and $\dim C^{\star2}<4k-2$, the square is indecomposable
if and only if $d(C^{\star2})\ge2$.
\end{lemma}
\begin{proof}
	Let $S\subseteq X$ have at most $2k-1$ points and fix $P\in S$.
	Split $S\setminus\{P\}$ into two groups of at most $k-1$ points each.
	By the arc condition, the span of each group avoids $P$. We can
	therefore choose a linear form for each group that vanishes on the
	group and is nonzero at $P$. Their product is a quadric that vanishes
	on $S\setminus\{P\}$ and is nonzero at $P$. As $P$ varies, these
	quadrics give all coordinate directions, so evaluation on $S$ is
	surjective.
	
	Thus any $2k-1$ or fewer quadratic evaluation columns are linearly
	independent. A nonzero word of $(C^{\star2})^\perp$ gives a dependence among the
	columns indexed by its support, so its weight is at least $2k$.

Write $D=C^{\star2}$. A weight-one word splits off a coordinate
summand. Conversely, if $d(D)\ge2$ and $D$ splits along two nonempty
coordinate sets, both summands are proper on their supports. Their
duals provide nonzero words of $D^\perp$ on the respective supports,
so each support has at least $2k$ coordinates. By the separation
bound each summand then has dimension at least $2k-1$, giving
$\dim D\ge4k-2$, a contradiction.
\end{proof}

\begin{lemma}\label{lem:hankel}
Let $k\ge5$, let $R\subset\PP^{k-1}_K$ be a rational normal curve,
and let $U$ be a hyperplane in $I_2(R)$. Suppose $V(U)$ contains a point
$P$ outside $R$. Then, as homogeneous ideals,
\[
 (U)=I(R)\cap I(L),
\]
where $L$ is either the point $P$ or a line through $P$. In the latter
case $L\cap R$ has scheme-theoretic length two, so $L$ is a secant or
tangent line. In particular, $V(U)=R\cup L$ is a reduced scheme.
\end{lemma}
\begin{proof}
	Put $d=k-1$ and choose coordinates in which $I(R)$ is generated
	by the $2\times2$ minors of the Hankel matrix with columns
	$v_i=(x_i,x_{i+1})^{\mathsf T}$ for $0\le i\le d-1$.
	Choose $a<b$ so that $Q=\det(v_a,v_b)$ satisfies $Q(P)\ne0$.
	Since $U$ is the kernel of evaluation at $P$ on $I_2(R)$,
	the ideal $J=(U)$ satisfies $I(R)=J+(Q)$.
	
	For each $i\notin\{a,b\}$, choose scalars $\alpha_i,\beta_i$ such that
	$v_i(P)=\alpha_i v_a(P)+\beta_i v_b(P)$. Let $L$ be the linear
	subspace defined by the entries of
	\[
	w_i=v_i-\alpha_i v_a-\beta_i v_b
	\qquad (i\notin\{a,b\}).
	\]
	It contains $P$ and is proper, since the first entry of each $w_i$
	is a nonzero linear form. On $L$ every column is a fixed linear
	combination of $v_a$ and $v_b$, so every minor restricts to a
	scalar multiple of $Q|_L$. Since $Q(P)\ne0$, the quadrics in $U$
	restrict to zero. Thus $J\subseteq I(L)$ and $R\cap L=V_L(Q|_L)$
	as schemes. If $\dim L\ge2$, this intersection would be a
	positive-dimensional closed subset of the irreducible curve $R$,
	forcing $R\subseteq L$ and contradicting nondegeneracy.
	Hence $L$ is a point or a line. In the line case, $R\cap L$ has
	length two.
	
	The determinant identity
	\[
	Qw_i=\det(w_i,v_b)v_a+\det(v_a,w_i)v_b
	\]
	holds in every characteristic. Both determinants on the right are
	linear combinations of minors and vanish at $P$, so they belong
	to $U$. Since the entries of the $w_i$ generate $I(L)$, we obtain
	\begin{equation}\label{eq:hankel-ideal-inclusion}
		QI(L)\subseteq J.
	\end{equation}
	Now $J\subseteq I(L)$, and $I(L)$ is prime with $Q\notin I(L)$.
	It follows that
	\[
	I(R)\cap I(L)=(J+(Q))\cap I(L)=J+QI(L)=J.
	\]
	Thus $J$ is saturated and radical.
\end{proof}

\begin{lemma}\label{lem:rnc-hull}
Let $X$ be the arc of an $[n,k]$ MDS code $C$ with $n\ge2k+3$,
$k\ge5$ and $h_X(2)=2k$. If its geometric quadratic hull contains a rational normal
curve $R$, then $I_2(X)$ is a hyperplane of $I_2(R)$,
$X\setminus R$ has at most two points, and
$\HH(X)_K=R\cup L$ as in Lemma~\ref{lem:hankel}. In particular,
$d(C^{\star2})\le2$.
Moreover, if a nonzero word of $C^{\star2}$ has at least $2k+1$ zero
coordinates, then such an $R$ exists and its marked points are precisely
those zero coordinates.
\end{lemma}
\begin{proof}
Work over $K$, with scalar extension understood.
If $R$ lies in the hull, then $I_2(X)\subset I_2(R)$ with codimension
one, since $h_R(2)=2k-1$. Some marked point lies outside $R$, as otherwise
$h_X(2)\le2k-1$. Lemma~\ref{lem:hankel} gives the asserted hull.
All marked points off $R$ lie on a point or line, so the arc condition
bounds their number by two. Any quadric in $I_2(R)\setminus I_2(X)$
evaluates to a nonzero word supported there, proving the distance bound.

For the last assertion, let $Z$ be the zero set of the word. Then
$|Z|\ge2k+1$ and $h_Z(2)=2k-1$ by Lemma~\ref{lem:quadratic-separation}
and the rank drop. Castelnuovo's lemma~\cite[Theorem~6]{BP} gives
$Z\subset R$ for a rational normal curve $R$. Since $h_R(2)=h_Z(2)$,
we have $I_2(X)\subseteq I_2(Z)=I_2(R)$, so $R$ lies in the hull.
The quadric representing the word vanishes identically on $R$,
whence $Z=X\cap R$.
\end{proof}

\subsection{Low-distance quadratic hulls}
\begin{proposition}\label{prop:low-distance-hull}
	Let $C$ be an $[n,k]$ MDS code over $\F_q$ with $k\ge5$ and
	$n\ge2k+3$. Suppose that $D=C^{\star2}$ has dimension $2k$ and
	minimum distance $\delta\le2$.
	
	There is a unique rational normal curve $R\subset\PP^{k-1}_K$
	containing exactly $n-\delta$ points of $X$. The coordinates indexed
	by $X\setminus R$ form the support of the unique minimum-weight
	word of $D$ up to nonzero scalar.
	
	The space $I_2(X)$ is a hyperplane of $I_2(R)$, and the quadratic
	hull is the reduced union
	\[
	\HH(X)_K=R\cup L
	\]
	as schemes. Both components descend to $\F_q$. There are two
	possibilities for $L$.
	\begin{enumerate}[label=\textup{(\roman*)}]
		\item \emph{Isolated point.} $L$ is a point outside $R$, and the
		Hilbert polynomial of the hull is $(k-1)s+2$.
		\item \emph{Secant or tangent line.} $L$ is a line meeting $R$
		in a scheme of length two. The hull is a connected curve of
		degree $k$ and arithmetic genus one, with Hilbert polynomial $ks$.
	\end{enumerate}
	If $\delta=2$, then $L$ is a line. Both cases occur for $\delta=1$
	(see Propositions~\ref{prop:BP-counterexample} and~\ref{prop:indecomp-dtwo}).
\end{proposition}
\begin{proof}
Choose a minimum-weight word $w$. Since it has at least $2k+1$ zeros,
Lemma~\ref{lem:rnc-hull} gives the asserted hull and identifies its zero
set with $X\cap R$. If $\delta=2$, the extra component contains two
points off $R$ and is therefore a line.

Any rational normal curve $R'$ through at least $n-\delta$ marked points
lies in the hull: a quadric through $X$ has more than $2k-2$ zeros on
$R'$ and thus vanishes identically there. The only component of the hull
of degree $k-1$ is $R$, so $R'=R$. Applying the same argument to every
minimum-weight word shows that it lies in the one-dimensional evaluation
image of $I_2(R)$, proving uniqueness up to scalar over $\F_q$.
Frobenius fixes the two components because they have different degrees.
The Hilbert polynomial of $R$ is $(k-1)s+1$; adding a disjoint point
gives $(k-1)s+2$, while adding a line meeting $R$ in length two gives
$(k-1)s+1+(s+1)-2=ks$ and a connected genus-one curve.
\end{proof}

\subsection{A scroll from two diagonal-operator chains}
The following elementary lemma describes a subspace with small growth
under a linear operator.

\begin{lemma}\label{lem:operator-chains}
Let $M$ be an endomorphism of a finite-dimensional vector space and
$W$ a subspace containing no nonzero $M$-invariant subspace. Then $W$
has a basis consisting of $r=\dim(W+MW)-\dim W$ chains
\[
 z_j,Mz_j,\ldots,M^{a_j}z_j\qquad(1\le j\le r).
\]
\end{lemma}
\begin{proof}
Set $W_i=\{x\in W:M^jx\in W\text{ for }0\le j\le i\}$. The descending
filtration $W_i$ terminates in zero, since its stable term is
$M$-invariant. The operator induces injections
$W_{i+1}/W_{i+2}\to W_i/W_{i+1}$.
Starting with the highest nonzero quotient and working downwards,
retain in $W_i$ the actual $M$-images of the chosen representatives
in $W_{i+1}$ and extend their classes to a basis of $W_i/W_{i+1}$
by new representatives.
Each new representative in $W_i$ starts a chain of length $i+1$;
its successive images give the prescribed basis elements in the lower
quotients. The chains together form a basis of $W$. Each contributes
one element to $W_0/W_1$, and
$\dim W_0/W_1=\dim(W+MW)-\dim W$, by the map $x\mapsto Mx+W$.
\end{proof}

\begin{proposition}\label{prop:extraction}
Let $C$ be an MDS code of length $2k+3$ and dimension $k\ge5$ with
$\dim C^{\star2}=2k$ and $d(C^{\star2})\ge2$. Over the algebraic closure,
a rational normal scroll of degree $k-2$, possibly a cone, contains
all its projective columns.
\end{proposition}
\begin{proof}
Work over the algebraic closure $K$ and write $D=C^{\star2}$, with
scalar extensions understood. Since $D$ has no weight-one word,
$D^\perp$ is not contained in any coordinate hyperplane. Thus a basis
$w,u,v$ of the three-dimensional $D^\perp$ can be chosen with every
$w_i\ne0$. For the nondegenerate symmetric pairing
\[
 \langle x,y\rangle_w=\sum_i w_ix_iy_i,
\]
we have $C\subseteq C^{\perp_w}$, since $w\in D^\perp$. The radical
of the restricted pairing on $C^{\perp_w}$ is
$C^{\perp_w}\cap(C^{\perp_w})^{\perp_w}=C$. Hence the induced pairing
on $E=C^{\perp_w}/C$ is nondegenerate, and
$\dim E=(2k+3-k)-k=3$.

Set $T=\operatorname{diag}(u_i/w_i)$ and $S=\operatorname{diag}(v_i/w_i)$.
Both send $C$ into $C^{\perp_w}$. Denote the induced maps from $C$ to
$E$ by $A$ and $B$. Since both operators are diagonal, they commute
and are self-adjoint for $\langle\ ,\ \rangle_w$. For $x,y\in C$,
\[
 \langle Ax,By\rangle_E=\langle Tx,Sy\rangle_w
 =\langle x,TSy\rangle_w=\langle Sx,Ty\rangle_w
 =\langle Bx,Ay\rangle_E.
\]
If $A$ is not surjective, its rank is at most two. Otherwise, for
$x\in\ker A$, the identity gives $\langle Bx,Ay\rangle_E=0$ for all
$y\in C$. Surjectivity and nondegeneracy imply $Bx=0$, so
$\ker A\subseteq\ker B$ and $B=LA$ for an endomorphism $L$ of $E$. Taking an eigenvalue $\lambda$ of $L$
gives $\rank(B-\lambda A)\le2$. In either case there is a non-scalar
diagonal operator $M=T$ or $M=S-\lambda T$ (by independence of $w,u,v$) with
\[
 \dim(C+MC)-k\le2.
\]
For every $\mu\in K$, the vector with entries $w_i(M_{ii}-\mu)$ is a
nonzero word of $D^\perp$. Lemma~\ref{lem:quadratic-separation} implies
that it has at most three zero coordinates. Hence each eigenspace of
$M$ is supported on at most three coordinates. Since $d(C)=k+4$,
$C$ contains no nonzero eigenvector of $M$. Any nonzero $M$-invariant
subspace of $C$ would contain an eigenvector over the algebraically
closed field $K$, so there is no such subspace.

By Lemma~\ref{lem:operator-chains}, $C$ has a basis of at most two
chains. A single chain would give $\dim C^{\star2}\le2k-1$, because the
coordinatewise products are spanned by $M^j(z\star z)$ for
$0\le j\le2k-2$, where $\star$ denotes coordinatewise multiplication. Thus there are exactly two chains, of lengths
$a+1$ and $b+1$ with $a+b=k-2$. Writing $m_i=M_{ii}$, their generator
columns have the form
\[
 (z_i,z_im_i,\ldots,z_im_i^a,\ y_i,y_im_i,\ldots,y_im_i^b)^{\mathsf T}.
\]
These are the standard parametrized points of the scroll $S(a,b)$
(up to interchanging $a,b$), which proves the assertion. All pairings
and rank arguments above are valid also in characteristic two.
\end{proof}

\subsection{Divisors on scrolls and the forced evaluation kernel}
\label{sec:scroll}
The following calculation applies to both the inverse theorem and the
higher-rank constructions in Section~\ref{sec:sharp-higher}. For $a=0$
it is important to work on the ruled surface rather than on its singular
image.

\begin{lemma}\label{lem:scroll-acm}
Let $\Sigma=\PP_{\PP^1}(\mathcal O(a)\oplus\mathcal O(b))$ with
$0\le a\le b$ and $d=a+b\ge1$. Write $H$ for the tautological class,
$F$ for a ruling fiber, and let $\nu:\Sigma\to S(a,b)\subset\PP^{d+1}$
be the tautological map. If $Y$ is an effective divisor with
\[
 Y\sim 2H-q_0F,\qquad 0\le q_0<d,
\]
then its scheme-theoretic image $Z=\nu(Y)$ is nondegenerate, has
saturated homogeneous ideal generated by quadrics, and satisfies
\[
 h_Z(s)=(2d-q_0)s+q_0-d+2\qquad(s\ge1).
\]
In particular, $\deg Z=2d-q_0$ and $p_a(Z)=d-q_0-1$.
If $a\ge1$, then $\nu$ is an embedding and $Z$ is linearly normal and ACM.
\end{lemma}
\begin{proof}
The scroll ideal is generated by $2\times2$ minors~\cite{EHscroll}.
Multiplication of binary forms gives surjectivity of ambient forms of
degree $s$ onto $H^0(\Sigma,sH)$ for all $s\ge0$, also when $a=0$.
By the definition of the scheme-theoretic image, $I_s(Z)$ is the
kernel of restriction to $H^0(Y,sH)$. The divisor sequence gives
\[
 I_s(Z)/I_s(S(a,b))\simeq H^0(\Sigma,(s-2)H+q_0F).
\]
This space vanishes for $s=0,1$, and for $s\ge2$ the splitting of the
scroll bundle gives the direct sum of spaces of binary forms of degrees
$(s-2-i)a+ib+q_0$ for $0\le i\le s-2$. Multiplication of binary forms
shows that these sections are generated by the degree-two ones (sections
of $q_0F$) and products of ambient linear forms. Hence $I(Z)$ is generated
by quadrics. Taking dimensions gives, for $s\ge2$,
\[
\begin{aligned}
 h_Z(s)&=(s+1)\left(1+\frac{ds}{2}\right)
 -(s-1)\left(q_0+1+\frac{d(s-2)}2\right)\\
 &=(2d-q_0)s+q_0-d+2.
\end{aligned}
\]
For $s=1$ the formula is $d+2$, by nondegeneracy.

If $a\ge1$, the scroll is ACM and the ideal-sheaf sequence reduces
$H^1(\PP^{d+1},\mathcal I_Z(s))=0$ to
$H^1(\Sigma,(s-2)H+q_0F)=0$. For $s\ge2$ this follows by pushing down
to $\PP^1$; for $s=1$ it follows from fiber degree $-1$.
For $s\le0$, Serre duality with $K_\Sigma=-2H+(d-2)F$ reduces it to
$H^1(\Sigma,-sH+(d-q_0-2)F)=0$, which holds by the same pushforward
since $d-q_0-2\ge-1$. Thus $Z$ is ACM and linearly normal.
\end{proof}

\begin{theorem}\label{th:scroll-all}
Let $k\ge5$, and let $X\subset\PP^{k-1}$ be an arc of $2k+3$ points
with $h_X(2)=2k$, lying on a rational normal scroll of degree $k-2$,
possibly a cone. Then its geometric quadratic hull contains a
nondegenerate integral curve. Moreover, if $d(C^{\star2})\ge2$, the
evaluation kernel on the ruling base (defined in the proof) has
splitting type $\mathcal O(k-4)\oplus\mathcal O(-2)\oplus\mathcal O(-3)$.
Under this distance hypothesis, the hull is the scheme-theoretic image
of an effective anticanonical divisor of class $2H-(k-4)F$ on the
ruled surface above the scroll, and its Hilbert function is $ks$ for
$s\ge1$. If $d(C^{\star2})\ge3$,
the hull is an integral,
linearly normal degree-$k$ curve of arithmetic genus one.
\end{theorem}
\begin{proof}
Work over the algebraic closure. Put $d=k-2$, $D=C^{\star2}$ and use
the notation of Lemma~\ref{lem:scroll-acm}. Thus $H^2=d$, $HF=1$ and
$F^2=0$. If $d(D)=1$, a word of weight one has $2k+2$ zeros, so
Lemma~\ref{lem:rnc-hull} already gives a rational normal curve in the
hull; assume henceforth that $d(D)\ge2$.
Choose one lift $\widetilde x_i$ of each marked point on $\Sigma$,
including an arbitrary lift on the contracted section if the vertex is
marked. Each ruling contains at most two lifts by the arc condition.
Let $t_i=\pi(\widetilde x_i)$, where $\pi:\Sigma\to\PP^1$ is the ruling.
Evaluation on these lifts gives an exact sequence on $\PP^1$:
\begin{equation}\label{eq:scroll-kernel}
 0\longrightarrow\mathcal K\longrightarrow
 \mathcal E:=\mathcal O(2a)\oplus\mathcal O(d)\oplus\mathcal O(2b)
 \longrightarrow\mathcal T:=\bigoplus_i k_{t_i}\longrightarrow0.
\end{equation}
Here $\mathcal E=\pi_*\mathcal O_\Sigma(2H)$; surjectivity follows from
independent evaluation at at most two points of each ruling. Choose the
evaluation trivializations to agree with the projective columns of $C$.
On global sections the image is $D$, by surjectivity of ambient quadrics
onto $H^0(\Sigma,2H)$. Consequently
\[
 h^0(\mathcal K)=d-1,\qquad h^1(\mathcal K)=3.
\]

By the splitting theorem for vector bundles on $\PP^1$, $\mathcal K$
is a sum of three line bundles. We claim none has degree $-4$ or less. Indeed, such a summand must be $\mathcal O(-4)$,
and the other summands must have degree at least $-1$, since
$h^1(\mathcal K)=3$. Dualizing~\eqref{eq:scroll-kernel} into
$\omega_{\PP^1}=\mathcal O(-2)$ gives the sheaf map
\[
 \mathcal K^*\otimes\omega_{\PP^1}\longrightarrow
 \mathcal{E}xt^1(\mathcal T,\omega_{\PP^1}).
\]
By Serre duality~\cite[Chapter~III]{Hartshorne}, including the identification
$H^0(\mathcal{E}xt^1(\mathcal T,\omega_{\PP^1}))\simeq H^0(\mathcal T)^*$,
the map on global sections is dual to the connecting map
$H^0(\mathcal T)\to H^1(\mathcal K)$, so its image is $D^\perp$.
Under the assumed splitting only the summand $\mathcal O(2)$ contributes
global sections. A morphism from this line bundle to each skyscraper
summand acts by evaluation times a scalar. Choosing an affine coordinate
in which all $t_i$ are finite therefore gives
\[
 D^\perp=\langle w,\,w\star t,\,w\star t^{\star2}\rangle,
 \qquad t=(t_i)_i.
\]
Every $w_i$ is nonzero, since otherwise $D$ contains a weight-one word.
Set $M=\operatorname{diag}(t_i)$. The displayed relations imply that
$C+MC$ is totally isotropic for the nondegenerate pairing
$\sum_i w_ix_iy_i$: products of its vectors are linear combinations of
products in $D$ multiplied coordinatewise by $1,t,t^{\star2}$.
Thus $\dim(C+MC)\le\lfloor(2k+3)/2\rfloor=k+1$.
Each eigenspace of $M$ is supported on at most two coordinates, so the
MDS code $C$ contains no nonzero invariant subspace.
Lemma~\ref{lem:operator-chains} makes $C$ a single chain, contradicting
$\dim C^{\star2}=2k$. This proves the claim, in every characteristic.

Since $h^0(\mathcal K)=d-1>0$ and $h^1(\mathcal K)=3$, the claim forces
\begin{equation}\label{eq:forced-splitting}
 \mathcal K\simeq\mathcal O(d-2)\oplus\mathcal O(-2)\oplus\mathcal O(-3).
\end{equation}
The nonnegative summand gives a section $f\in H^0(\Sigma,2H-(d-2)F)$
vanishing on all the lifts. Its divisor $Y=(f)_0$ is anticanonical,
since $K_\Sigma=-2H+(d-2)F$, and $H\cdot Y=d+2=k$. Every quadric through $X$ restricts to a multiple of
$f$ by a section of $(d-2)F$, and conversely all such multiples occur.
Hence $I_2(X)=I_2(\nu(Y))$. Lemma~\ref{lem:scroll-acm} identifies
$\HH(X)_K$ with the scheme-theoretic image of $Y$, with Hilbert function
$ks$ for $s\ge1$.

If every component of $Y$ had degenerate image, a noncontracted
component of $H$-degree $e$ could contain at most $e+1\le2e$ lifts:
its image spans a proper space of dimension at most $e$, and the arc
condition bounds the number of marked points in that span. Summing
over the reduced components gives at most $2H\cdot Y$ lifts off the
contracted section, which itself contains at most one lift. Thus $Y$
could contain at most $2(d+2)+1=2d+5$ lifts, fewer than $2d+7$. There is therefore a
component with nondegenerate integral image $T$. Its degree is at least
$d+1$ by the minimal-degree bound. In degree $d+1$ it is a rational
normal curve~\cite{EHscroll}, which Lemma~\ref{lem:rnc-hull} excludes
when $d(D)\ge3$.

Assume $d(D)\ge3$. Then $\deg T=d+2$, so its strict transform is the
only noncontracted component of $Y$, with multiplicity one. On a cone,
the contracted section may also occur; its multiplicity is at most one
because $F\cdot Y=2$ and the nondegenerate component is not a fiber.
If present, the contracted section has class $H-dF$ and the other
component has class $H+2F$; their intersection number is two. Hence $Y$
is reduced: it is an effective Cartier divisor on the smooth ruled
surface with every component of multiplicity one. Its image is
irreducible because any contracted component maps to a point already
on $T$. The scheme-theoretic image is reduced as well: its defining
ideal sheaf is the kernel of $\mathcal O_{S(a,b)}\to\nu_*\mathcal O_Y$,
and a local function whose power restricts to zero on the reduced
scheme $Y$ itself restricts to zero. The Hilbert polynomial $ks$
gives degree $k$ and arithmetic genus one. Riemann--Roch and Serre duality
on the integral curve give $h^0(T,\mathcal O_T(1))=k$, so it is linearly
normal as well.
\end{proof}

\subsection{The inverse theorem and square distance}

\begin{proof}[Proof of Theorem~\ref{th:inverse}]
Write $D=C^{\star2}$. If $d(D)\le2$, Proposition~\ref{prop:low-distance-hull} gives a
reduced, reducible geometric hull. Suppose $d(D)\ge3$. By
Lemma~\ref{lem:rnc-hull}, every nonzero word of $D$ has at most $2k$
zeros, also after scalar extension. Thus for any $2k+3$ marked points
$X_J$, puncturing identifies $D$ with $(C|_J)^{\star2}$, which has
minimum distance at least three. Moreover $I_2(X_J)=I_2(X)$ by the
same zero bound. Proposition~\ref{prop:extraction} and
Theorem~\ref{th:scroll-all} applied to $X_J$ therefore identify
$\HH(X)_K$ with a linearly normal integral degree-$k$ curve of
arithmetic genus one. Together with the low-distance case, this proves (i)$\Rightarrow$(ii),
(i)$\Rightarrow$(iii), and (ii)$\Rightarrow$(i), as well as geometric
reducedness in all cases.

Conversely, if $E$ is as in (iii), every nonzero section of
$\mathcal O_E(2)$ has at most $2k$ distinct zeros. Hence
$d(D)\ge n-2k\ge3$. Since $n>2k$, every quadric through $X$ vanishes
identically on $E$, so $E\subseteq\HH(X)_K$. The hull is integral by
what we have proved, and equality of the two integral curves follows.
This also proves uniqueness and descent to $\F_q$.
The two low-distance types and their distances are given by
Proposition~\ref{prop:low-distance-hull}. In the integral case the
same bound on the zeros of quadratic sections gives $d(D)\ge n-2k$,
while the Singleton bound gives $d(D)\le n-2k+1$. This proves all
the stated distance possibilities. The sharpness of the length
threshold is established independently in Proposition~\ref{prop:length-sharp}.
\end{proof}

\begin{corollary}\label{cor:all-length}
Let $C$ be an $[n,k]$ MDS code over a finite field, with $k\ge5$ and $n\ge2k+3$. Let $X$ be its set of projective columns and $D=C^{\star2}$. If $\dim D=2k$ and $d(D)\ge3$, then every subset $X_J$ of $2k+3$
marked points satisfies $I_2(X_J)=I_2(X)$. The quadratic hull is a
geometrically integral curve $E$ of degree $k$ and arithmetic genus one,
and
\[
 d(D)=
 \begin{cases}
 n-2k,& \text{if $X$ contains a reduced $2k$-point quadric section of $E$},\\
 n-2k+1,& \text{otherwise}.
 \end{cases}
\]
In the first case the zero sets of the minimum-weight words, viewed as subsets of $X$, are exactly these quadric sections.
\end{corollary}
\begin{proof}
The hull and puncturing assertions were proved in Theorem~\ref{th:inverse}.
A quadric representing a nonzero word cuts out a Cartier divisor of
length $2k$ on $E$. It has $2k$ distinct marked zeros precisely when
these form a reduced quadric section. Conversely, such a section
$Z\subseteq X$ gives a nonzero word of weight $n-2k$: choose a quadric
in $I_2(Z)\setminus I_2(X)$ over $\F_q$, which is possible because both
spaces are defined over $\F_q$ and the inclusion is strict. If no
such section exists, every nonzero word has at most $2k-1$ zeros, and
the Singleton bound gives $d(D)=n-2k+1$.
\end{proof}

\begin{corollary}\label{cor:hull-hilbert}
Let $X$ be an arc with $n\ge2k+3$, $k\ge5$, and $h_X(2)\le2k$.
For $H=\HH(X)_K$, one has $h_H(0)=1$ and $h_H(1)=k$, and the
following table gives all the possibilities for $s\ge2$.
\begin{center}
\begin{tabular}{@{}lcc@{}}
\toprule
$H$ & $h_H(s)$, $s\ge2$ & ACM? \\
\midrule
Rational normal curve $R$ & $(k-1)s+1$ & Yes \\
$R\sqcup\{P\}$ & $(k-1)s+2$ & No \\
$R\cup L$ (secant or tangent line) & $ks$ & Yes \\
Integral genus-one curve & $ks$ & Yes \\
\bottomrule
\end{tabular}
\end{center}
In particular, $H$ is arithmetically Cohen--Macaulay (ACM) if and
only if it is connected. At rank $2k$, both connected types have Hilbert series
\[
 \operatorname{Hilb}_H(t)=\frac{1+(k-2)t+t^2}{(1-t)^2}.
\]
\end{corollary}
\begin{proof}
The rational normal curve is ACM with Hilbert function $(k-1)s+1$.
In the low-distance cases, use the notation of Lemma~\ref{lem:hankel},
and let $A_W$ denote the homogeneous coordinate ring of a subscheme
$W$. The standard exact sequence of graded modules
\[
 0\longrightarrow A_H\longrightarrow A_R\oplus A_L
 \longrightarrow K[x_0,\ldots,x_{k-1}]/(I(R)+I(L))\longrightarrow0
\]
computes the Hilbert function. Since $I(R)=(I_2(X),Q)$ and $I_2(X)\subset I(L)$, the last term is $A_L/(Q|_L)$.
For an isolated point it is $K[z]/(z^2)$, giving the stated function
in degrees $s\ge2$ and $h_H(1)=k$. The disjoint union is not ACM:
$H^1(\PP^{k-1},\mathcal I_H)\ne0$, since $h^0(H,\mathcal O_H)=2$.
For a line, the last term is the coordinate ring of a degree-two
hypersurface in $\PP^1$, with Hilbert function $1,2,2,\ldots$.
It is Cohen--Macaulay of dimension one; $A_R\oplus A_L$ has depth two,
so the depth lemma makes $A_H$ Cohen--Macaulay of dimension two.
The resulting Hilbert function is $ks$ for $s\ge1$.

For an integral genus-one hull, Theorem~\ref{th:scroll-all} gives
$h_H(s)=ks$ for $s\ge1$, including in the cone case. On any integral
genus-one curve $E$, its dualizing sheaf is trivial: a nonzero section
exists by duality and, since the sheaf is torsion-free of rank one and
degree zero, the section is an isomorphism. Hence every torsion-free
rank-one sheaf $\mathcal F$ of positive degree satisfies
$H^1(E,\mathcal F)=0$ and $h^0(E,\mathcal F)=\deg\mathcal F$.
Indeed, a nonzero map $\mathcal F\to\mathcal O_E$ would be injective
and force $\deg\mathcal F\le0$. Applied to $\mathcal O_E(s)$, this
shows $h^0(E,\mathcal O_E(s))=ks$ for $s\ge1$. Equality with the
coordinate-ring Hilbert function, together with $h^0(\mathcal O_E)=1$
and vanishing in negative degrees, proves that $E$ is ACM. Summing
$h_H(s)=ks$ for $s\ge1$ gives the asserted Hilbert series.
\end{proof}

Thus even in rank $2k$, the Hilbert function, degree, arithmetic genus,
connectedness, and the ACM property together cannot distinguish the
integral type from the line type. Section~\ref{sec:sharp-higher} shows
that at higher ranks this ambiguity persists even for MDS squares.

\subsection{Recognition by low-degree and low-dimensional AG codes}

We make explicit the connection with Couvreur's Question~1. For a
smooth projective geometrically integral curve $Y$ over a finite
field $F$, let $C_L(Y,\mathcal P,A)$ denote the AG code obtained by
evaluating $L(A)=H^0(Y,\mathcal O_Y(A))$ at an ordered tuple
$\mathcal P=(p_1,\ldots,p_n)$ of distinct $F$-rational points disjoint
from the support of an $F$-rational divisor $A$. The divisor need not
be effective. The degree condition $2\deg A<n$ ensures that quadratic
relations on the evaluated points extend to the entire image of the
curve; in genus at most one this condition can be replaced, in the
recognition criterion below, by a bound on the dimension of a
containing code.

\begin{corollary}\label{cor:ag-recognition}
Let $C$ satisfy the hypotheses of Theorem~\ref{th:inverse}, let
$F/\F_q$ be a finite extension, and write $C_F=C\otimes_{\F_q}F$.
The following conditions are equivalent:
\begin{enumerate}[label=\textup{(\roman*)}]
\item $d(C^{\star2})\ge3$ and every marked point of the integral hull
$E_F$ admits an $F$-rational lift to its normalization.
\item $C_F$ is contained in an AG code $C_L(Y,\mathcal P,A)$ on a
smooth projective geometrically integral curve $Y/F$ of genus at most
one, with $2\deg A<n$.
\item $C_F$ is contained in an AG code on a smooth projective
geometrically integral curve of genus at most one, with the containing
code of dimension at most $k+1$.
\end{enumerate}
In the affirmative case one may take $Y$ to be the normalization and
$\deg A=k$. If $E_F$ is smooth, then $C_F$ equals the resulting
AG code of genus one; if $E_F$ is singular, then $C_F$ is a
codimension-one subcode of a $[n,k+1]$ (possibly extended) GRS code. Consequently either containment property holds over some finite
extension of $\F_q$ if and only if $d(C^{\star2})\ge3$. If
$d(C^{\star2})\le2$, no AG containment with $2\deg A<n$ exists,
even allowing arbitrary genus and finite scalar extension.
\end{corollary}
\begin{proof}
We first prove (iii)$\Rightarrow$(ii). Let $B=C_L(Y,\mathcal P,A)$
be a containing code with $g=g(Y)\le1$ and $k\le\dim B\le k+1$.
Put $Q=\sum_{i=1}^n p_i$ and write $\ell(A)=h^0(Y,\mathcal O_Y(A))$.
The evaluation kernel is $L(A-Q)$, so
$\dim B=\ell(A)-\ell(A-Q)$. If $\deg A\ge n$, Riemann--Roch gives
$\ell(A)=\deg A+1-g$, and $\ell(A-Q)\le\deg A-n+1$ by the general
bound for a line bundle of nonnegative degree on an integral curve.
Thus $\dim B\ge n-g\ge n-1>k+1$, a contradiction. Hence
$\deg A<n$ and evaluation is injective. Since $\ell(A)\ge k\ge5$,
$\deg A>0$, and Riemann--Roch in genus at most one gives
$\deg A=\dim B+g-1\le k+1$. Therefore $2\deg A\le2k+2<n$.

To prove (ii)$\Rightarrow$(i), note that evaluation on $\mathcal P$
is injective since $\deg A<n$. Lift the rows of a
generator matrix of $C_F$ to $k$ independent sections of
$\mathcal O_Y(A)$. They define a morphism to $\PP^{k-1}_F$ after
removing their common base divisor, which is disjoint from
$\mathcal P$ because no column of the generator matrix is zero.
The morphism sends $p_i$ to the marked point $x_i$. Each quadric in
$I_2(X)$ evaluated on the $k$ sections is a section of
$\mathcal O_Y(2A)$ vanishing on all $n$ evaluation points. Since
$2\deg A<n$, it is identically zero. Thus the geometric image is
integral, contains all marked points, and is contained in the quadratic
hull. In either reducible type of Theorem~\ref{th:inverse}, no one
component contains all marked points: some are off $R$ and at least
$n-2$ are on $R$, by Proposition~\ref{prop:low-distance-hull}.
Consequently $d(C^{\star2})\ge3$. The image is then the integral
curve $E_F$, since it is not a point and is closed by properness. As $Y$ is normal, the dominant
morphism factors through the normalization of $E_F$, giving an
$F$-rational lift of each $x_i$. This argument does not require a
bound on the genus of $Y$.

For (i)$\Rightarrow$(ii) and (iii), assume the integral case and
choose such rational lifts $p_i$ on the normalization $\nu:Y\to E_F$. They are distinct because
the $x_i$ are distinct. The curve $Y$ is smooth, projective and
geometrically integral over the perfect field $F$. It has genus one
if $E_F$ is smooth and genus zero otherwise, by the genus formula
for normalization. The line bundle $\mathcal M=\nu^*\mathcal O_{E_F}(1)$
has degree $k$. The pullbacks of ambient linear forms give a
$k$-dimensional subspace of $H^0(Y,\mathcal M)$. At each $p_i$, choose
a fiber trivialization corresponding to the given generator column.
By weak approximation on the smooth curve, a rational section
$\sigma$ of $\mathcal M$ can be chosen regular and nonzero at all
$p_i$ and with the prescribed nonzero value in each fiber. Indeed,
starting from any rational section, one can prescribe the requisite
orders and leading coefficients of a rational multiplier at the
finitely many $p_i$. Then $A=\operatorname{div}(\sigma)$ has degree
$k<n/2$, avoids $\mathcal P$, and dividing the pulled-back sections
by $\sigma$ realizes the original code as a subcode of
$C_L(Y,\mathcal P,A)$ with its given coordinate scalings. Riemann--Roch
and injectivity of evaluation give dimension $k$ for this AG code in
genus one and $k+1$ in genus zero. In the latter case $Y\simeq\PP^1_F$
because it has a rational point, so the AG code is GRS (possibly extended). Finally, every
marked point has a lift over a finite extension, and the finitely
many lifts can be made rational over a common extension.
\end{proof}

\paragraph{Scope of Question~1.}
Couvreur's Question~1 is an existence question without a degree or
codimension restriction on the containing AG code. His Example~14
already exhibits a genus-one noncontainment obstruction outside the
MDS class, based on the number of rational points. Within the long
MDS class at $\gamma=1$, unrestricted containment is always possible,
even over the original field, but may convey no structural
information. Indeed, if the integral hull is smooth, it has at least
$n$ rational points. If it is singular, its normalization has genus
zero and at least $n-1$ rational points, giving $n\le q+2$. In the
reducible cases at least $n-2$ marked points lie on a rational normal
curve defined over $\F_q$, giving $n\le q+3$. In the latter two cases
$q\ge n-3\ge10$. By the elliptic-curve trace existence theorem
\cite[Theorem~4.1]{Waterhouse}, there is an elliptic curve over $\F_q$
with at least $q+3$ rational points: take trace $-2$ in odd
characteristic and $-3$ in characteristic two, both coprime to the
characteristic and within the Hasse bound. Thus in every case a
smooth curve of genus one has at least $n$ rational points. On such
a curve choose $n$ distinct rational evaluation points and a rational
divisor $A$ of degree greater than $n$ with disjoint support (move a
divisor away from these points by weak approximation). Riemann--Roch
then makes the evaluation code the whole space $\F_q^n$.
Corollary~\ref{cor:ag-recognition} gives a nonvacuous strengthening:
it characterizes exactly when the containing genus-at-most-one code
can have dimension at most $k+1$, with defining degree less than
$n/2$. In particular, the indecomposable distance-two cases are
counterexamples to this bounded version, not to unrestricted
containment.

\section{The Ball--Pepe projection conjecture}\label{sec:projection}
We prove Theorem~\ref{th:BP-main} for every $n\ge2k+3$ at quadratic
rank at most $2k$. We first classify the projected quadrics, then
count failing centers and give a uniform family of counterexamples.

We will use the following general observation. For any finite point set
$X$ and any linear projection $\pi_\Lambda$, a quadric vanishing on
$\pi_\Lambda(X\setminus\Lambda)$ pulls back to a quadric in $I_2(X)$:
it also vanishes at all points of $X\cap\Lambda$, where the projection
coordinates vanish simultaneously. Thus it vanishes on the quadratic
hull. The projected marked set and the reduced geometric image of the
hull have exactly the same quadratic equations. If $X$ and $\Lambda$
are defined over $\F_q$, this also identifies their space over $\F_q$
with that of the projected rational points of the hull. No estimate on
the number of surviving marked points is needed.

We also use a standard degree argument: two independent quadrics
containing a nondegenerate integral quartic in $\PP^3$ have no common
factor (otherwise the curve lies in a plane). Their complete intersection
has degree four and no embedded components, so it is the quartic as a
scheme. In particular, the quartic has arithmetic genus one and exactly
two independent quadrics.

\subsection{Projections of integral genus-one hulls}
\begin{theorem}
\label{th:BP-projection}
Let $X\subset\PP^{k-1}(\F_q)$ be an arc of $n\ge2k+3$ points,
where $k\ge5$, and suppose that its code $C$ satisfies
\[
 \dim C^{\star2}=2k,\qquad d(C^{\star2})\ge3.
\]
Let $E=\HH(X)_K$, where $K=\overline{\F}_q$. For any $k-4$
distinct points of $E$, let $\Lambda$ be their span and let $E'$ be
the closure of the projection of $E$ from $\Lambda$ to $\PP^3_K$.
Then $\dim\Lambda=k-5$ and exactly one of the following holds.
\begin{enumerate}[label=(\roman*)]
\item If none of the selected points is singular on $E$, then $E'$
 is a linearly normal integral quartic of arithmetic genus one,
 \emph{scheme-theoretically} the complete intersection of two
 linearly independent quadrics. In particular, $\dim I_2(E')=2$.
\item If one of the selected points is the (necessarily unique)
 singular point of $E$, then $E'$ is a rational normal cubic. Its ideal is
 generated by three linearly independent quadrics, and
 $\dim I_2(E')=3$.
\end{enumerate}
If the span $\Lambda$ is defined over $\F_q$, then the projected
curve and its space of quadrics are defined over $\F_q$.
\end{theorem}
\begin{proof}
	By Theorem~\ref{th:inverse}, $E$ is a linearly normal integral
	curve of degree $k$ and arithmetic genus one. Put
	$L=\mathcal O_E(1)$ and let $Z$ be the reduced subscheme of the
	$k-4$ center points.
	
	As in the proof of Corollary~\ref{cor:hull-hilbert}, every torsion-free
rank-one sheaf $\mathcal F$ of positive degree satisfies
$H^1(E,\mathcal F)=0$ and $h^0(E,\mathcal F)=\deg\mathcal F$. In particular,
	\[
	V=H^0(E,L\otimes\mathcal I_Z)
	\]
	has dimension four. By linear normality, $V$ is precisely the space
	of ambient linear forms vanishing on $Z$. Hence the center points
	are independent and span a $(k-5)$-plane.
	
	\smallskip\noindent
	\emph{The center lies in the smooth locus.}
	Then $Z$ is Cartier, and the projection extends to the map given
	by $M=L(-Z)$, a line bundle of degree four. For every length-two
	subscheme $T\subset E$, the sheaf $M\otimes\mathcal I_T$ has
	degree two, so its first cohomology vanishes. Thus $M$ separates
	length-two subschemes and embeds $E$ as a linearly normal quartic
	$E'\subset\PP^3$ of arithmetic genus one.
	
Since $h^0(E,M^{\otimes2})=8$, at least two independent quadrics
vanish on $E'$. The preceding degree argument gives the claimed
complete intersection and $\dim I_2(E')=2$.
	\smallskip\noindent
	\emph{The center contains a singular point.}
	The genus formula for normalization gives
	$\nu\colon\PP^1_K\to E$ and shows that
	$\nu_*\mathcal O_{\PP^1}/\mathcal O_E$ has length one at the
	unique singular point $s$. Its annihilator is the ideal
	$\mathcal I_s$, so this ideal is the conductor. Write
	$\mathcal I_s=\nu_*\mathcal O_{\PP^1}(-\Delta)$. The quotient
	$\nu_*\mathcal O_{\PP^1}/\mathcal I_s$ has length two, with one
	contribution from each of
	$\nu_*\mathcal O_{\PP^1}/\mathcal O_E$ and
	$\mathcal O_E/\mathcal I_s$. Hence $\deg\Delta=2$.
	
	Write $Z=\{s\}\sqcup Z_0$. By the projection formula,
	\[
	L\otimes\mathcal I_Z
	\simeq \nu_*\bigl(\nu^*L(-\Delta-\nu^{-1}Z_0)\bigr).
	\]
	The line bundle on $\PP^1_K$ has degree $k-2-(k-5)=3$.
	Thus the projection uses the complete cubic system on $\PP^1_K$.
	Its image is the twisted cubic, whose ideal is generated by the
	three minors of a $2\times3$ Hankel matrix. This proves (ii).
	
	If $\Lambda$ is defined over $\F_q$, the projection is defined
	over $\F_q$. Since $E$ also descends to $\F_q$, the reduced image
	closure and its space of quadrics descend as well.
\end{proof}

\subsection{A complete criterion for the Ball--Pepe projections}
\label{subsec:BP-full}
For a reducible hull, independence of the selected points must be
imposed. We will reduce the relevant projections to a hyperplane of
the five-dimensional space of quartic binary forms. The following
calculation identifies the image from the rank of the Hankel matrix
of its defining functional.

\begin{lemma}
\label{lem:quartic-projection-catalecticant}
Let $V\subset H^0(\PP^1_K,\mathcal O(4))$ be a four-dimensional
hyperplane, say $V=\ker\lambda$ for a nonzero functional $\lambda$.
In homogeneous coordinates $[s:t]$ on $\PP^1$, write
$\lambda_i=\lambda(s^{4-i}t^i)$; equivalently $\lambda_i=\lambda(T^i)$
in the affine notation $T=t/s$. Set
\[
 \mathsf H(\lambda)=
 \begin{pmatrix}
  \lambda_0&\lambda_1&\lambda_2\\
  \lambda_1&\lambda_2&\lambda_3\\
  \lambda_2&\lambda_3&\lambda_4
 \end{pmatrix}.
\]
If $\Gamma\subset\PP^3$ is the closure of the rational map
defined by $V$, then
\begin{center}
\begin{tabular}{@{}ccl@{}}
\toprule
$\operatorname{rank}\mathsf H(\lambda)$ & $\dim I_2(\Gamma)$ & Image curve $\Gamma$ \\
\midrule
1 & 3 & Twisted cubic \\
2 & 2 & Nodal or cuspidal integral quartic, complete intersection \\
3 & 1 & Smooth rational quartic \\
\bottomrule
\end{tabular}
\end{center}
\end{lemma}
\begin{proof}
	Write $S_j=H^0(\PP^1,\mathcal O(j))$ and $V=\ker\lambda$.
	For a length-two divisor $\Delta=(b)_0$, with $0\ne b\in S_2$,
	the restriction of $S_4$ to $\Delta$ is surjective with kernel
	$bS_2$. Thus the image of $V$ on $\Delta$ has dimension one if
	$b\in\ker\mathsf H(\lambda)$ and dimension two otherwise.
	In the first case, $[\lambda]$ lies in the span of the image of
	$\Delta$ on the rational normal quartic $R_4$. This span is a
	secant line or a tangent line according as $\Delta$ is reduced
	or double.
	
	The catalecticant has rank one precisely when $\lambda$ is
	proportional to evaluation at a point. Indeed, in rank one,
	write $\mathsf H(\lambda)=c vv^{\mathsf T}$. The Hankel condition
	gives $v_0v_2=v_1^2$, so $[v]=[s^2:st:t^2]$ for some
	$[s:t]\in\PP^1$. The entries of the matrix then identify $\lambda$
	with evaluation at $[s:t]$ up to scalar. Conversely, point
	evaluation gives a rank-one matrix. In this case, removing the
	common linear factor from $V$ gives the complete cubic system.
	Its image is a twisted cubic with three independent quadrics.
	
	In ranks two and three, $V$ is base-point-free, since a base
	point would make $\lambda$ proportional to evaluation there.
	The image $\Gamma$ is nondegenerate in $\PP^3$, so its degree
	is at least three. The degree of the map times the degree of
	$\Gamma$ is four. Hence the map $\PP^1\to\Gamma$ is birational
	and $\Gamma$ is an integral quartic.
	
	Suppose the catalecticant has rank two. Its kernel determines a
	unique divisor $\Delta$ of length two. Since $V$ restricts to a
	one-dimensional space on $\Delta$, the products of sections of
	$V$ have at most a one-dimensional image on $\Delta$. Restriction
	from $S_8$ to $\Delta$ has rank two, so these products span a
	space of dimension at most eight. Thus at least two independent
	quadrics contain $\Gamma$, and the degree argument at the beginning
of this section identifies it as their complete intersection.
	
	If $\Delta$ consists of two distinct points, the map identifies
	them. If $\Delta=2p$, the differential vanishes at $p$. In the
	latter case, no other point $q$ can have the same image as $p$,
	since $V$ would also have a one-dimensional restriction to
	$p+q$, contrary to the uniqueness of $\Delta$. The total
	$\delta$-invariant is one, so the two cases give a node and a
	cusp, respectively.
	
	Finally, in rank three, $V$ separates every length-two subscheme.
	It therefore embeds $\PP^1$ as a smooth rational quartic.
	Since $\dim\operatorname{Sym}^2 V=10$ and $\dim S_8=9$, at least
	one quadric contains $\Gamma$. Two independent quadrics would make
	$\Gamma$ a complete intersection of arithmetic genus one. Hence
	there is exactly one independent quadric.
\end{proof}

\begin{theorem}
\label{th:BP-complete-obstruction}
Let $X\subset\PP^{k-1}(\F_q)$ be an arc of $n\ge2k+3$ points,
$k\ge5$, with $h_X(2)\le2k$. Set
$H=\HH(X)_K$ for $K=\overline{\F}_q$ (a reduced scheme by
Theorem~\ref{th:inverse} and Castelnuovo's lemma).
Choose any $k-4$ distinct, linearly independent points $Z\subset H$,
let $\Lambda=\langle Z\rangle$, and write $H_Z$ for the reduced
closure of the image of $H\setminus\Lambda$ in $\PP^3_K$.
Then $H_Z$ fails to lie on two linearly independent quadrics if and
only if both of the following conditions hold:
\begin{enumerate}[label=(\roman*)]
\item $H=R\sqcup\{P\}$, where $R$ is a rational normal curve and $P$ is
an isolated point (in particular $h_X(2)=2k$ and $d(C^{\star2})=1$);
\item $P\in Z$ and the Hankel matrix defined below is nonsingular.
\end{enumerate}
In the isolated-point case with $P\in Z$, identify $R$ with $\PP^1$
via its complete degree-$(k-1)$ linear system. Let $B$ be a binary
form of degree $k-5$ whose zero divisor is $Z\setminus\{P\}$ on $R$,
and let $\lambda_P$ be a nonzero functional on
$H^0(\PP^1,\mathcal O(k-1))$ representing $P$. Define the nonzero
functional $\lambda(f)=\lambda_P(Bf)$ on $H^0(\PP^1,\mathcal O(4))$.
In an affine coordinate $T$, its Hankel matrix is
\[
 \mathsf H(\lambda)=\begin{pmatrix}
 \lambda(1)&\lambda(T)&\lambda(T^2)\\
 \lambda(T)&\lambda(T^2)&\lambda(T^3)\\
 \lambda(T^2)&\lambda(T^3)&\lambda(T^4)
 \end{pmatrix}.
\]
In this case $\dim I_2(H_Z)=4-\operatorname{rank}\mathsf H(\lambda)$;
in particular the failure condition is $\det\mathsf H(\lambda)\ne0$.
In every other case $\dim I_2(H_Z)\ge2$. In the line case $H=R\cup L$,
there are exactly two quadrics if $Z\cap R$ avoids the support of
$L\cap R$ and $|Z\setminus R|<2$, and exactly three otherwise.
The rank is independent of the parametrization of $R$
(Remark~\ref{rem:intrinsic-catalecticant}).

If $\Lambda$ is defined over $\F_q$, the geometric image, the
projected finite hull and the projected marked set have the same
space of quadrics over $\F_q$. In particular, the same criterion and
dimension statements hold for both finite projections.
\end{theorem}
\begin{proof}
By the hull classification, the rational normal curve and the integral
genus-one cases follow from complete cubic projection and
Theorem~\ref{th:BP-projection}, respectively. Otherwise $H=R\cup T$,
where $T$ is an isolated point or a secant or tangent line. Put
$A=Z\cap R$ and $r=|Z\setminus R|$. Projection from $\langle A\rangle$
removes the binary factor $B$ with divisor $A$ and maps $R$ by its
complete system of degree $3+r$.

If $T=L$ is a line, put $\Delta=L\cap R$ (a length-two divisor) and
$\Delta_A=\Delta-\min(\Delta,A)$. The image of $L$ after this first
projection is the span of $\Delta_A$ on the residual curve: restriction
to $\Delta$ after multiplication by $B$ factors through restriction to
$\Delta_A$ followed by an injection. This statement includes double
divisors and the empty divisor (when the line is in the center).
Independence gives $0\le r\le\deg\Delta_A\le2$.
If $r=\deg\Delta_A$, the remaining center is the entire residual span,
so its removal leaves the complete cubic system and no extra component.
If $r=0<\deg\Delta_A$, the image is a twisted cubic with at most an
additional secant or tangent line; the cubic quadrics vanish on its
length-two intersection, so the line imposes at most one more condition.
A residual span of degree one is already a point of the cubic.
The only other possibility is $r=1$, $\deg\Delta_A=2$. The projection
center on the residual rational normal quartic lies on the residual
line but not on the quartic: the first projection is an isomorphism on
$L$, and its two-point intersection scheme maps to $\Delta_A$. By
Lemma~\ref{lem:quartic-projection-catalecticant}, its projection is an
integral genus-one quartic. The residual line maps to a point on this
quartic. The stated counts follow, since a surviving secant or tangent line
to the cubic imposes exactly one condition: the cubic is cut out by
its quadrics.

If $T=P$ is isolated and $r=0$, the cubic has at most one additional
point in its projected hull, imposing at most one condition. If $r=1$,
then $P\in Z$ and the residual quartic system is exactly
$\ker\lambda$, where $\lambda(f)=\lambda_P(Bf)\ne0$ by independence.
The point $P$ contributes no image. The formula and the failure
criterion now follow directly from
Lemma~\ref{lem:quartic-projection-catalecticant}.

For a center whose span is defined over $\F_q$, equality of the three
spaces of quadratic forms follows from the pullback observation at the beginning of
this section. In particular, they are all one-dimensional in the
failure case.
\end{proof}

\begin{remark}
\label{rem:intrinsic-catalecticant}
Let $W=H^0(\PP^1,\mathcal O(2))$. The matrix in
Theorem~\ref{th:BP-complete-obstruction} represents the symmetric
bilinear form
\[
 B_\lambda:W\times W\longrightarrow K,
 \qquad (u,v)\longmapsto\lambda(uv).
\]
Consequently a change of basis of $W$ replaces the matrix by
$A^{\mathsf T}\mathsf H(\lambda)A$, up to a nonzero scalar.
Changing the parametrization of the rational normal curve induces
such a change of basis (and a nonzero scalar in the functional).
Therefore $\operatorname{rank}\mathsf H(\lambda)$ and the condition
$\det\mathsf H(\lambda)\ne0$ are intrinsic, including when the
center contains points at infinity. In particular, the determinant
criterion is not dependent on a chosen affine coordinate.
\end{remark}

\subsection{Counting failing centers}\label{subsec:existence-centers}
\begin{proposition}\label{prop:isolated-centers}
Let $X\subset\PP^{k-1}(\F_q)$ be an arc of $n\ge2k+3$ points, with
$k\ge5$ and $h_X(2)=2k$. If its geometric quadratic hull is
$R\sqcup\{P\}$, with $R$ a rational normal curve and $P$ an isolated
point, then at least $\binom{n-3}{k-5}$ distinct failing projection
centers are spanned by $P$ and $k-5$ marked points of $R$.
For fixed $k,n$, this bound is attained over every sufficiently large
finite field, in arbitrary characteristic. If $k\ge6$, equality holds precisely when the
functional $\ell$ representing $P$ on the space of degree-$(k-1)$
binary forms has a nonzero cubic $h$ with $\ell(hS_{k-4})=0$, where
$S_j=H^0(\PP^1,\mathcal O(j))$, whose zero divisor contains two marked
points in its support.
\end{proposition}
\begin{proof}
The point $P$ belongs to $X$ because $h_X(2)>h_R(2)$; the other
$n-1$ marked points lie on $R$. Also $P$ lies on no secant or tangent
line of $R$, since every quadric through $R$ and $P$ would contain
such a line, contradicting the isolated-point hypothesis.

Write $S_j=H^0(\PP^1,\mathcal O(j))$ and $d=k-1$, and represent $P$
by $\ell\in S_d^*$. The catalecticant map
\[
 A_\ell:S_{d-2}\longrightarrow S_2^*,\qquad
 A_\ell(f)(g)=\ell(fg)
\]
is surjective. Otherwise some nonzero $g\in S_2$ satisfies
$\ell(gS_{d-2})=0$, so $\ell$ factors through restriction to the
length-two divisor $(g)_0$, placing $P$ on its secant or tangent line.

For a functional $\ell$ of degree $d\ge5$ with $A_\ell$ surjective,
call a cubic $h\in S_3$ an annihilator if $\ell(hS_{d-3})=0$.
The space of cubic annihilators has dimension at most one. Indeed,
if $h_1,h_2$ are independent and $b=\gcd(h_1,h_2)$ has degree $e\le2$,
then
\[
 h_1S_{d-3}+h_2S_{d-3}=bS_{d-e}.
\]
Both sides have dimension $d+1-e$, as the intersection on the left
consists of multiples of the least common multiple of degree $6-e$.
This would give a nonzero annihilator of degree at most two, contrary
to surjectivity of $A_\ell$ (multiply by a form to obtain degree two
if necessary).

If $l_a\in S_1$ is nonzero and vanishes at $a\in\PP^1$, contraction to
$\ell_a(f)=\ell(l_af)$ loses rank precisely when some nonzero
$g\in S_2$ satisfies $\ell(l_agS_{d-3})=0$. Equivalently, the unique
cubic annihilator exists and vanishes at $a$. There are thus at most
three bad points, and at most two are marked: three distinct marked
roots would put $P$ in their span, contrary to the arc condition.
The same argument applies after each projection from marked curve
points. Indeed, projection from $j$ marked points takes the remaining
configuration to an arc in $\PP^{k-1-j}$: independence of any
$k-j$ projected columns is equivalent to independence after adjoining
the $j$ center columns. At every stage at which a new choice is needed,
the residual degree is at least five, so the three-point dependence
would contradict that arc property.

At each of the $m=k-5$ successive choices, at most two available
marked points are bad. This gives at least $(n-3)(n-4)\cdots(n-3-m+1)$
ordered choices with final catalecticant rank three. Ranks cannot
increase under contraction, so every successful subset is counted
exactly $m!$ times. Distinct subsets give distinct centers by the arc
condition: a $(k-5)$-plane contains at most $k-4$ marked points.
The bound follows from Theorem~\ref{th:BP-complete-obstruction}.

For $m>0$, equality holds precisely when the original cubic annihilator
exists and its zero divisor contains two marked points in its support.
Necessity follows because fewer than two initial bad points gives a
strictly larger count. For sufficiency, as long as the degree is at
least five, that cubic remains an annihilator after contraction at
any point outside its support and remains unique while rank is three.
Hence choosing either marked root makes the rank drop, whereas every
subset avoiding both roots preserves rank to degree four. There are
exactly $\binom{n-3}{k-5}$ such subsets. For $m=0$ the bound is automatic.

To see sharpness, choose $n-1$ distinct marked points on $R$ and one
unmarked point $b$. Take $P$ in the plane spanned by two of the marked
points and $b$, with all three coefficients nonzero. Choose it outside
the hyperplanes spanned by any $k-1$ marked points. None contains the
plane because none contains $b$. Over $\F_q$ with $q\ge n$, choose all
$n$ curve parameters in $\F_q$. Each forbidden hyperplane cuts the
coefficient space $\F_q^3$ in a proper linear subspace, and the three
coordinate hyperplanes exclude zero coefficients. If
$q>3+\binom{n-1}{k-1}$, their union cannot cover $\F_q^3$.
Thus such $P$ exists over every sufficiently large field. The resulting
$X$ is an arc of quadratic rank $2k$. Its functional $\ell$ is a sum
of three evaluations with nonzero coefficients, so $A_\ell$ has rank
three by independence of evaluations at three distinct points in both
$S_2$ and $S_{d-2}$. Thus $P$ lies on no secant or tangent line, and
Lemma~\ref{lem:hankel} gives the isolated-point hull. The product of the three support linear forms is a cubic annihilator,
with exactly two marked roots. Thus equality follows from the criterion
above (and is automatic for $k=5$). The construction persists under
finite field extension.
\end{proof}

\begin{proof}[Proof of Theorem~\ref{th:BP-main}]
Theorem~\ref{th:BP-complete-obstruction} gives (i)$\Rightarrow$(ii).
The pullback observation at the beginning of this section gives
(ii)$\Rightarrow$(iii). To see (iii)$\Leftrightarrow$(iv), choose a set
$S$ of $k-4$ marked indices. The linear forms on $\PP^{k-1}$
vanishing at these points form a four-dimensional space, since the
corresponding columns are independent. Their evaluations at the
remaining columns generate $\Short_S(C)$, and their projective
columns are the projected marked points in $\PP^3$. Thus, writing
$X_S$ for that projected set, we have
\[
 \dim(\Short_S(C)^{\star2})=10-\dim I_2(X_S).
\]
This proves the equivalence, and Theorem~\ref{th:BP-complete-obstruction}
shows that each failing marked center has exactly one quadric, hence
square dimension nine. Distinct sets $S$ span distinct centers by
the arc condition. If the hull is disconnected, the classification
in Table~\ref{tab:quadratic-hulls} and Proposition~\ref{prop:isolated-centers}
give a failing marked center, so (iii)$\Rightarrow$(i). The same
proposition proves the sharp count, and the pullback observation
establishes the assertion over $\F_q$ for rational centers.
\end{proof}

\subsection{Counterexamples in every dimension}

\begin{proposition}\label{prop:BP-counterexample}
For every $k\ge5$, $n\ge2k+3$, and prime $p>n^{k-1}$, the point set
\[
 X=\{[1:t:t^2:\cdots:t^{k-1}]:t=1,\ldots,n-1\}
   \cup\{P\}\subset\PP^{k-1}(\F_p),
 \qquad P=[0:0:1:0:\cdots:0],
\]
is an arc of $n$ points with $h_X(2)=2k$ and $d(C^{\star2})=1$.
The same construction with suitably chosen distinct nonzero parameters
$t_1,\ldots,t_{n-1}$ works over every finite field $\F_q$ satisfying
\[
 q>n-1+\binom{n-2}{k-2}.
\]
In either construction, projection from $P$ together with \emph{any}
$k-5$ of the marked curve points gives exactly one independent
quadric, both on the geometric image and on the finite projected
point set. Consequently Ball--Pepe's Conjecture~7 fails in every
dimension $k\ge5$ over all sufficiently large finite fields, with no
restriction on the characteristic.
\end{proposition}
\begin{proof}
	\emph{The arc condition.}
	Put $N=n-1$. Any $k$ curve points are independent. A hyperplane
	through $k-1$ curve points with parameter set $T$ restricts, after
	normalization, to $\prod_{a\in T}(t-a)$. Its value at $P$ is the
	coefficient of $t^2$, namely $(-1)^{k-3}e_{k-3}(T)$. Thus we need
	$e_{k-3}(T)\ne0$ for every such $T$.
	
	For the prime-field construction, take $t_i=i$ for $1\le i\le N$.
	Each $e_{k-3}(T)$ is a positive integer at most
	$\binom{k-1}{2}N^{k-3}<p$, so the required condition holds.
	Over an arbitrary finite field, consider
	\[
	G(t_1,\ldots,t_N)=
	\prod_{i=1}^N t_i
	\prod_{i<j}(t_i-t_j)
	\prod_{\substack{S\subseteq\{1,\ldots,N\}\\|S|=k-1}}
	e_{k-3}(t_i:i\in S).
	\]
	Each factor is a nonzero polynomial in every characteristic, and
	the degree in each variable is at most $N+\binom{N-1}{k-2}$.
	If $q$ exceeds this bound, successive univariate interpolation
	gives a tuple in $\F_q^N$ at which $G$ is nonzero. The parameters
	are then nonzero and distinct, and the arc condition holds.
	
	\smallskip\noindent
	\emph{The quadratic hull.}
	The quadratic monomials restrict on $R$ to the powers
	$1,t,\ldots,t^{2k-2}$, which are independent on the $N$ chosen
	parameters. The quadric $x_0x_4-x_2^2$ vanishes on $R$ and is
	nonzero at $P$. Thus $h_X(2)=2k$ and $d(C^{\star2})=1$.
	In Lemma~\ref{lem:hankel}, the two Hankel rows at $P$ span
	$\langle e_1,e_2\rangle$, with indices starting at zero. Requiring
	both rows to lie in this plane forces every coordinate other than
	$x_2$ to vanish. Hence the quadratic hull is $R\sqcup\{P\}$ as a
	scheme.
	
	\smallskip\noindent
	\emph{Projection.}
	For any $k-5$ selected parameters, let $g=\prod(t-a_i)$ (or $1$
	when $k=5$), and write $g_j=[t^j]g$. The residual quartic functional
	is $\lambda(f)=[t^2](gf)$. Thus
	\[
	\mathsf H(\lambda)=\begin{pmatrix}
	 g_2&g_1&g_0\\ g_1&g_0&0\\ g_0&0&0
	\end{pmatrix},\qquad \det\mathsf H(\lambda)=-g_0^3\ne0,
	\]
	since all parameters are nonzero. Theorem~\ref{th:BP-complete-obstruction}
	gives exactly one independent quadric for both projected sets.
\end{proof}

\begin{example}\label{ex:BP-1009}
The thirteen-point arc in~\eqref{eq:thirteen-points} is the construction of
Proposition~\ref{prop:BP-counterexample} with $k=5$, parameters
$1,\ldots,12$, and center $P=[0:0:1:0:0]$. The explicit arc check gives
the example over $\F_{1009}$, below the uniform prime bound
$(2k+3)^{k-1}$. The twelve projected points lie on exactly one
independent quadric, $z_0z_3-z_1z_2=0$.
\end{example}

\section{Higher small-square strata: sharpness of genus-one recognition}
\label{sec:sharp-higher}
For $s\ge1$, the Schur power $C^{\star s}$ is the linear span of
coordinatewise products of $s$ codewords. The degree-$s$ monomials
evaluated at the generator columns span $C^{\star s}$, so
$h_X(s)=\dim C^{\star s}$.

We now consider $\dim C^{\star2}=2k-1+\gamma$ with
$2\le\gamma\le k-3$. We first construct an MDS code and an MDS square
by using a monomial evaluation space. The missing exponents force an
extra tangent line in the quadratic hull. We then identify the hull
scheme-theoretically and construct a smooth comparison curve with
the same Hilbert function.
\subsection{MDS counterexamples in every higher stratum}

\begin{theorem}
\label{th:mds}
Let $k\ge5$, $2\le\gamma\le k-3$, and $n\ge 2(k+\gamma-2)+3$.
Put
\[
 M=k+\gamma-2,\qquad
 A=\{0,1\}\cup\{\gamma+1,\gamma+2,\ldots,M\},\qquad
 r=2k-1+\gamma.
\]
For every prime $p$, there is an $[n,k]$ MDS code $C$ over a finite
extension of $\F_p$ whose columns are the points
\[
  x(t_i)=[1:t_i:t_i^{\gamma+1}:\cdots:t_i^M],\qquad 1\le i\le n,
\]
for suitable distinct nonzero parameters $t_i$, with the following properties:
\begin{enumerate}[label=\textup{(\roman*)},leftmargin=*]
\item Its square is an $[n,r,n-r+1]$ MDS code. In particular,
$C^{\star2}$ is indecomposable and its minimum distance can be
arbitrarily large as $n$ increases.
\item Over $K=\overline{\F}_p$, let $T\subset\PP^{k-1}_K$ be the smooth rational curve of degree
$M$ parametrized by $x(t)$ together with its point at infinity, and let
$L=\langle e_0,e_1\rangle$ be its tangent line at $x(0)$ (coordinate
vectors indexed by $A$). Then $I_2(X)=I_2(T)$ and $T\cup L\subseteq\HH(X)_K$.
The scheme equality $\HH(X)_K=T\cup L$ is proved in
Theorem~\ref{th:acmhull}.
\item For every integer $s\ge2$ satisfying $n>sM$,
\[
 \dim C^{\star s}=
 \begin{cases}
 s(k+\gamma-1)-\gamma+1,&2\le s\le\gamma,\\[2pt]
 s(k+\gamma-2)+1,&s\ge\gamma.
 \end{cases}
\]
The formulas coincide at $s=\gamma$. 
\end{enumerate}
Moreover, one may take $t_i=i$ over the prime field $\F_p$ whenever
\[
 p>r!\,n^{2Mr}.
\]
\end{theorem}

\begin{proof}
Since $M\ge2\gamma+1$, the sums using exactly $j$ exponents from
$[\gamma+1,M]$ and $s-j$ from $\{0,1\}$ fill the interval
$[j(\gamma+1),jM+s-j]$. For $s\ge2$ the intervals with $1\le j\le s$
overlap or are adjacent. Therefore
\begin{equation}\label{eq:all-sumsets}
 sA=([0,s]\cup[\gamma+1,sM])\cap\mathbb Z.
\end{equation}
In particular $|2A|=2k-1+\gamma=r$. If $n>sM$, evaluation of the
monomials indexed by $sA$ is injective, by the polynomial zero bound.
Counting the exponents proves (iii).

For either exponent set $A$ or $2A$, the determinant of the corresponding
square evaluation matrix on any subset of parameters is a nonzero
polynomial in those parameters in every characteristic: its permutation
terms have distinct exponent vectors. The product of all these
determinants, the parameters and their pairwise differences is nonzero.
Choose a nonvanishing tuple over $\overline{\F}_p$; it lies in a finite
extension of $\F_p$. The two evaluation codes are MDS. The square is indecomposable:
if it split into two nonzero summands, the Singleton bounds for both
would force $n-r\ge2(d(C^{\star2})-1)=2(n-r)$, impossible since $r<n$.
This proves (i).

For the explicit prime-field choice, generalized Vandermonde determinants
on distinct positive integers are nonzero: a nonzero real polynomial
with $h$ monomials has at most $h-1$ positive roots, by induction using
Rolle's theorem after dividing by its lowest monomial. Each relevant
integer determinant has absolute value at most $r!n^{2Mr}$ by the
Leibniz formula, so none vanishes modulo a prime above this bound.

The monomial map $\PP^1\to T$ is an embedding: the quotients
$X_1/X_0$ and $X_{M-1}/X_M$ recover the affine parameters on its two
standard charts. Thus $T$ is smooth rational of degree $M$, and
$L=V(X_j:j\ge\gamma+1)$ is its tangent at $x(0)$.
Since $n>2M$, a quadric through $X$ vanishes identically on $T$.
The exponents $0,1,2$ occur uniquely among the quadratic monomials
(as $X_0^2,X_0X_1,X_1^2$), so every quadric through $T$ also vanishes
on $L$. This proves (ii).
\end{proof}

\subsection{A scheme-theoretic sharpening and the first separating degree}
\label{sec:scheme}
The extra tangent line meets the rational curve in length $\gamma+1$.
We apply the common scroll-divisor calculation of Lemma~\ref{lem:scroll-acm}.

\begin{theorem}
\label{th:acmhull}
Keep the notation and hypotheses of Theorem~\ref{th:mds}; in
particular $k\ge5$, $2\le\gamma\le k-3$,
$M=k+\gamma-2$, and $n>2M$.  Over an algebraic closure let
$T$ and $L$ be as in that theorem. Then:
\begin{enumerate}[label=\textup{(\roman*)},leftmargin=*]
\item The quadratic hull is the \emph{reduced scheme}
\[
 \HH(X)_K=T\cup L
\]
and the union is a connected arithmetically Cohen--Macaulay
curve, with saturated homogeneous ideal generated by quadrics.
\item Its degree and arithmetic genus are
\[
 \deg\HH(X)_K=M+1=k+\gamma-1,
 \qquad p_a(\HH(X)_K)=\gamma.
\]
Its Hilbert function is, for every $s\ge1$,
\[
 h_{\HH(X)_K}(s)
     =s(M+1)-\gamma+1.
\]
Thus the entire Hilbert function agrees with that of the
linearly normal embedding of a smooth genus-$\gamma$ curve by
a complete line bundle of degree $M+1$.
\item For every $1\le s\le\gamma$, the degree-$s$ forms
vanishing on $T$ are precisely those vanishing on $T\cup L$:
\[
 I_s(T)=I_s(T\cup L).
\]
However, the degree-$(\gamma+1)$ form
\[
 G=X_1^{\gamma+1}-X_0^\gamma X_{\gamma+1}
\]
vanishes on $T$ but not identically on $L$, and
\[
 I(T)=\bigl(I_2(X),G\bigr)
\]
as homogeneous ideals; in particular $V(I_2(X),G)=T$ as schemes.
Therefore $\gamma+1$ is the first
degree at which a hypersurface through $T$ can remove the
extraneous component of its quadratic hull.
\end{enumerate}
\end{theorem}

\begin{proof}
Set $a=k-3$, so that $a\ge\gamma$ and
$M=a+\gamma+1$.  Rename the ambient coordinates
\[
 (X_0,X_1,Y_0,\ldots,Y_a),\qquad
 Y_j=X_{\gamma+1+j}.
\]
The $2\times2$ minors of
\[
 \begin{pmatrix}
 X_0&Y_0&Y_1&\cdots&Y_{a-1}\\
 X_1&Y_1&Y_2&\cdots&Y_a
 \end{pmatrix}
\]
define the smooth rational normal scroll
$\Sigma=S(1,a)\subset\PP^{k-1}$. It contains both
$T$ and $L$. Write $H$ for its hyperplane class and $F$
for the ruling class; then $H^2=a+1$, $H\cdot F=1$, $F^2=0$.
The scroll projection restricts to an isomorphism from each
of $T$ and $L$ to $\PP^1$, and their degrees give
\[
 L\sim H-aF,\qquad T\sim H+\gamma F.
\]
Their intersection is supported at $x(0)$ and has length
$T\cdot L=\gamma+1$: on the affine chart $X_0=1$ the
scroll has coordinates $t=X_1$ and $b=Y_0$, and the two
sections have equations $b=t^{\gamma+1}$ and $b=0$.
Consequently
\begin{equation}\label{eq:scroll-divisor}
 Y:=T+L\sim 2H-(a-\gamma)F.
\end{equation}

By Theorem~\ref{th:mds}, every quadric through $T$ also vanishes on $L$,
so $I_2(X)=I_2(T)=I_2(Y)$. Lemma~\ref{lem:scroll-acm}, applied with
$d=a+1$ and $q_0=a-\gamma$, gives quadratic generation of $I(Y)$.
Consequently $\HH(X)_K=Y$ as schemes. The same lemma gives the ACM
property and the degree, genus and Hilbert function in (ii). The union is reduced and
connected since $T,L$ are distinct integral curves meeting at $x(0)$.
The comparison with a smooth genus-$\gamma$ curve follows by normal
generation~\cite{Mumford} and Riemann--Roch, since $M+1\ge2\gamma+2$.

Finally, the ideal-sheaf quotient
$\mathcal I_T/\mathcal I_Y$ is the ideal of
$Z=T\cap L$ inside $L$, namely
$\mathcal O_L(-Z)\simeq\mathcal O_{\PP^1}(-\gamma-1)$.
Since $Y$ is ACM, taking global sections yields
\[
 I_s(T)/I_s(Y)\simeq H^0(L,\mathcal O_L(s-\gamma-1)).
\]
This vanishes for $s\le\gamma$. The form $G$ restricts to
$X_1^{\gamma+1}$ on $L$, cutting out $Z$, and its class generates the
quotient in degree $\gamma+1$. In every larger degree the quotient is
spanned by products of this class with ambient forms (whose restrictions
to $L$ give all binary forms). Thus $I(T)=I(Y)+(G)=(I_2(X),G)$,
as homogeneous ideals, proving (iii).
\end{proof}

\begin{corollary}
\label{cor:sharp}
Within the MDS class, the condition that $C^{\star2}$ be MDS
(and hence satisfy the largest possible square distance) does
not force the quadratic hull to be geometrically integral
in \emph{any} small-square stratum
$\dim C^{\star2}=2k-1+\gamma$ with $2\le\gamma\le k-3$.
Thus the distance-only recognition theorem at $\gamma=1$
cannot be extended even to $\gamma=2$.
\end{corollary}

\begin{remark}
With $k=5$, $\gamma=2$, $n=20$, and $p=100003$,
let $C$ be the evaluation of
$\langle1,t,t^3,t^4,t^5\rangle$ at $1,\ldots,20$.
For any five of these parameters, the coefficient of $t^2$
in their monic root polynomial has absolute value strictly
between $0$ and $\binom{5}{2}20^3=80000<p$, so $C$ is MDS.
Since
$A+A=[0,10]$, the square is the ordinary
$[20,11,10]$ Reed--Solomon code. The quadratic hull is the reduced union $T\cup L$, while $C^{\star2}=\operatorname{RS}_{11}$,
$C^{\star3}=\operatorname{RS}_{16}$, and
$C^{\star4}=\F_p^{20}$.  Here $\operatorname{RS}_j$ denotes the unweighted Reed--Solomon code
of dimension $j$ on the same evaluation set. Every Schur power is
MDS, although a normally generated degree-six genus-two model has
cubic dimension $17$. This example uses a prime much smaller than the
uniform sufficient bound in Theorem~\ref{th:mds}.
\end{remark}

\begin{corollary}
\label{cor:hilbertobstruction}
For every $k\ge5$, $2\le\gamma\le k-3$, and
$n>2(k+\gamma-1)$, there are two $[n,k]$ MDS codes over a common
finite field of any prescribed characteristic whose squares are both
$[n,2k-1+\gamma]$ MDS codes.
Both quadratic hulls are geometrically reduced, connected, ACM,
and defined by quadrics, with degree $k+\gamma-1$, arithmetic genus
$\gamma$, and identical Hilbert functions. One hull is a smooth
geometrically integral curve, whereas the other is reducible.
In particular, these invariants, even taken together, do not recognize
geometric irreducibility in any of these small-square strata.
\end{corollary}

\begin{proof}
The reducible example is supplied by Theorems~\ref{th:mds}
and~\ref{th:acmhull}. For the smooth example, take any smooth projective
curve of genus $\gamma$ over the algebraic closure of the prescribed
prime field and a line bundle of degree $k+\gamma-1\ge2\gamma+2$.
Such curves exist in every characteristic. The complete linear series
embeds the curve as $E\subset\PP^{k-1}$ by Riemann--Roch and very
ampleness. The normal generation theorem of Mumford and the quadratic
generation theorem of Saint-Donat~\cite{Mumford,SD,Homma} imply that
$E$ is projectively normal and its saturated ideal is generated by
quadrics. It is ACM (normal generation gives the required ideal-sheaf
vanishing in nonnegative degrees, and negative degrees have no
sections). Riemann--Roch gives the same Hilbert function
$h_E(s)=s(k+\gamma-1)-\gamma+1$ for $s\ge1$.

Finally, choose a general ordered $n$-tuple of distinct points on $E$.
The complete hyperplane and quadratic series have dimensions $k$
and $r=2k-1+\gamma$, respectively. For either series of dimension $m$,
one can choose $m$ distinct points imposing independent conditions,
inductively choosing a point at which a remaining nonzero section
does not vanish. Thus the independence requirements for every
$k$-subset and every $r$-subset are finitely many nonempty open
conditions on the irreducible parameter space $E^n$. Their
intersection is nonempty. The resulting code and its square are
MDS, and $n>2\deg E$ ensures $I_2(X)=I_2(E)$; quadratic generation
then identifies the hull with $E$ as a scheme. Both constructions may be made over the algebraic closure of the
same prescribed prime field by Theorem~\ref{th:mds}. The smooth curve
and chosen points are defined over a finite extension of that field; extending
both codes to a common finite field preserves their parameters and
all the geometric properties. This completes the construction.
\end{proof}

The Hilbert functions in Corollary~\ref{cor:hilbertobstruction} refer
to the \emph{quadratic hulls}, not to the marked sets. Indeed, for the
monomial construction $I_s(X)=I_s(T)$ whenever $n>sM$. When
$n>(\gamma+1)(M+1)$, both evaluation constructions have the same
Schur-power dimensions for $1\le s\le\gamma$, whereas at $s=\gamma+1$
the dimension for the smooth curve exceeds that for the monomial
construction by one. This is exactly the first separating degree in
Theorem~\ref{th:acmhull}.

\begin{proof}[Proof of Theorem~\ref{th:higher-main}]
Apply Corollary~\ref{cor:hilbertobstruction} for the two codes, with
$C_1$ the smooth construction and $C_2$ the monomial construction.
Theorem~\ref{th:acmhull} gives the scheme structure, contact length,
and first separating equation for the second hull. For
$n>(\gamma+1)(k+\gamma-1)$, the degree bounds on evaluation and the
Schur-power calculation immediately above give the two asserted
Schur-power comparisons.
\end{proof}

\section{Further sharpness phenomena}\label{sec:examples}
The genus-one theorem does not require uniform position: its
distance-three boundary includes cuspidal examples for which uniform
position fails already in degree two. Nor can indecomposability of
the square replace the distance condition. We record these
phenomena and show that the length threshold is sharp.

\subsection{A distance-three example that fails uniform position}
At the threshold $n=2k+3$, the square can have minimum distance three and the curve recovered by Theorem~\ref{th:inverse} can be singular. We construct an example with a cusp. Couvreur~\cite[Example~10]{Couvreur} computes the square dimension for a linear series on $\PP^1$ that omits the monomial $t$. Interchanging the homogeneous coordinates gives the model below, which omits $t^{k-1}$. The choice of evaluation points ensures the MDS property and makes the distance bound an equality.

\begin{example}\label{ex:cuspidal-up}
For $k\ge5$, choose a prime $p>4k(k+1)$, put $M=k(2k-1)$, and set
\[
 T=\{1,2,\ldots,2k+2,-M\},\qquad
 X=\{[1:t:\cdots:t^{k-2}:t^k]:t\in T\}
\]
over $\F_p$. A set of $k$ columns is dependent precisely when a nonzero polynomial of degree at most $k$ with no $t^{k-1}$ term vanishes at its $k$ parameters. Such a polynomial must be a scalar multiple of the product of the corresponding linear factors. The dependence criterion is therefore that the $k$ parameters sum to zero.

Using the indicated integer representatives, the sum of any $k$ positive parameters lies strictly between $0$ and $p$. If the set contains $-M$, the other $k-1$ parameters have sum at most $M-(k-2)(k-3)/2$. The total then lies strictly between $-p$ and $0$. Thus $X$ is an arc.

The pairwise sums of the exponents in $\{0,\ldots,k-2,k\}$ form the set $\{0,\ldots,2k-2,2k\}$. Since $|T|=2k+3>2k$, evaluation on $T$ is injective on polynomials of degree at most $2k$. The square therefore has dimension $2k$ and minimum distance at least three. The elements of $T_0=\{1,\ldots,2k-1,-M\}$ sum to zero. Hence $\prod_{a\in T_0}(t-a)$ has zero coefficient of $t^{2k-1}$ and belongs to the space of polynomials defining the square. Its evaluation has weight three.

The columns lie on the monomial curve parametrized by $[1:t:\cdots:t^{k-2}:t^k]$. Near infinity, the parameter $u=1/t$ on its normalization gives $[u^k:u^{k-1}:\cdots:u^2:1]$. The completed local ring is $K[[u^2,u^3]]$, so the point at infinity is a cusp. A quadric through $X$ pulls back to a polynomial of degree at most $2k$ vanishing on $T$, hence vanishes on the entire monomial curve. The quadratic hull is an integral curve by Theorem~\ref{th:inverse}, so it equals this monomial curve.

The $2k$ quadratic evaluation columns indexed by $T_0$ have rank at most $2k-1$, since a nonzero word of the square vanishes there. By Lemma~\ref{lem:quadratic-separation} they have rank exactly $2k-1$. The full quadratic evaluation matrix has rank $2k$, so another set of $2k$ columns has rank $2k$. Thus the configuration fails uniform
position already in degree two: equal-size subsets need not have equal
quadratic evaluation ranks.
\end{example}

\subsection{Secant and tangent hulls and indecomposability}
\label{subsec:distance-two-indecomposable}
\begin{proposition}\label{prop:indecomp-dtwo}
For each $k\ge5$, $n\ge2k+3$, and $\delta\in\{1,2\}$, over every
sufficiently large finite field there are $[n,k]$ MDS codes with
$\dim C^{\star2}=2k$ and $d(C^{\star2})=\delta$ whose geometric
quadratic hull is $R\cup L$, with $L$ a secant or a tangent line
of a rational normal curve $R$. Both line types occur for both values
of $\delta$. When $\delta=2$, the square is indecomposable.
\end{proposition}
\begin{proof}
Let $R$ be the degree-$(k-1)$ rational normal
curve and let $\Delta$ be any length-two divisor on $R$ (two distinct
points or a double point). Put $L=\langle\Delta\rangle$.
For $\delta=1,2$, choose $n-\delta$ distinct points of $R$ off
$\operatorname{Supp}(\Delta)$, and $\delta$ distinct points of
$L\setminus R$ avoiding the hyperplanes spanned by $k-1$ of the
curve points. None of these hyperplanes contains $L$, since it cuts
$R$ in exactly its $k-1$ marked points. Any $k$ marked points
including two points of $L\setminus R$ are independent as well:
a linear form vanishing on them would vanish on the length-$k$
divisor consisting of $\Delta$ and the other $k-2$ curve points,
which is impossible for a nonzero binary form of degree $k-1$.
Thus the configuration is an arc. For fixed $k,n$, these choices can
be made over every sufficiently large $\F_q$: choose $\Delta$ and all
curve points rational, and exclude at most
$2+\binom{n-\delta}{k-1}$ points of the line before selecting the
$\delta$ extra points. Since $n-\delta\ge2k+1$, the marked curve points
have quadratic ideal $I_2(R)$ in degree two. The restrictions of $I_2(R)$ to
$L$ span the one-dimensional space of quadrics on $L$ vanishing
on $\Delta$ (they cannot all vanish because $R$ is cut out by
quadrics). Evaluation at the $\delta$ additional points increases
the quadratic rank by one, and the new one-dimensional subcode has
weight $\delta$ on its nonzero words. Any word nonzero on the curve
coordinates has weight at least $n-\delta-(2k-1)+1\ge3$ there.
Hence the square distance is $\delta$, and
Proposition~\ref{prop:low-distance-hull} identifies the hull as $R\cup L$.
Indecomposability for $\delta=2$ follows from
Lemma~\ref{lem:quadratic-separation}.
\end{proof}

Thus indecomposability of the Schur square, the condition used in
Couvreur's recognition question, does not imply irreducibility of the
quadratic hull, even in the first non-GRS stratum.

\begin{example}
\label{ex:distance-two-1009}
Work over $\F_{1009}$. Write $r(t)=(1,t,t^2,t^3,t^4)$ for the
vector representative of the curve point. Take $k=5$, $t_i=i$ for
$1\le i\le11$, $a=20$, $b=21$, $u=1$, and $v=3$. Then
\[
 X=\{[1:t:t^2:t^3:t^4]:1\le t\le11\}
   \cup\{[r(20)+r(21)],[r(20)+3r(21)]\}.
\]
The arc condition can be checked exactly without a matrix search:
a hyperplane through four curve points with parameters in $S$ evaluates
on $r(a)+u r(b)$ as $\prod_{t\in S}(a-t)+u\prod_{t\in S}(b-t)$.
For $u=1,3$, let
\[
 F_u=\prod_{\substack{S\subseteq\{1,\ldots,11\}\\|S|=4}}
 \left(\prod_{t\in S}(20-t)+u\prod_{t\in S}(21-t)\right).
\]
Direct modular multiplication gives $F_1\equiv613$ and
$F_3\equiv131\pmod{1009}$, both nonzero. Thus neither new point
lies in a hyperplane spanned by four original points. The other
five-point independence conditions follow from Vandermonde
independence, as in the preceding proof. Hence the code is MDS;
the preceding proposition proves its square dimension, minimum
distance two, and indecomposability. This example complements the distance-one
counterexample in Proposition~\ref{prop:BP-counterexample}:
the latter has an isolated component, whereas this example has
a secant-line component and every independent center satisfies
the two-quadric projection conclusion.

For an explicit distance-one example with the same hull, replace
$[r(20)+3r(21)]$ by $r(12)$. The product defining $F_1$, now taken
over the four-element subsets of $\{1,\ldots,12\}$, is congruent to
$509$ modulo $1009$, so the new configuration is an arc. Its square
has dimension $10$ and distance one, and its geometric quadratic
hull is $R\cup\langle r(20),r(21)\rangle$, by the preceding construction.
\end{example}

\subsection{Realization of the geometric types}
\begin{proposition}\label{prop:realization}
For every $k\ge5$, $n\ge2k+3$, and prime $p$, all the types in
Table~\ref{tab:quadratic-hulls} occur over finite extensions of $\F_p$.
More precisely, both secant-line and tangent-line hulls occur with
square distance one and two, and each of the smooth, nodal and
cuspidal integral genus-one types occurs with square distance
$n-2k$ and $n-2k+1$.
\end{proposition}
\begin{proof}
Work over $K=\overline{\F}_p$. All choices made below descend to a
finite extension. The rational normal curve and the isolated-point
case follow from the standard GRS construction and
Proposition~\ref{prop:BP-counterexample}, respectively.

The secant and tangent cases with either distance are given by
Proposition~\ref{prop:indecomp-dtwo}.

For the integral types, a smooth genus-one curve embedded by a
complete line bundle of degree $k$ has hyperplane and quadratic
ranks $k$ and $2k$ by normal generation~\cite{Mumford} and Riemann--Roch.
For the nodal and cuspidal types use, respectively, the parametrizations
\[
 [1+t^k:t:t^2:\cdots:t^{k-1}],\qquad
 [1:t:\cdots:t^{k-2}:t^k].
\]
The first series has square spanned by $t,t^2,\ldots,t^{2k-1},1+t^{2k}$:
the products of $t,\ldots,t^{k-1}$ supply $t^2,\ldots,t^{2k-2}$,
and multiplication by $1+t^k$ supplies the remaining terms, also
in characteristic two. The second square is spanned by
$1,t,\ldots,t^{2k-2},t^{2k}$. Both have dimension $2k$.
In either parametrized case the integral image is birational to $\PP^1$,
and the pullback of an ambient quadric has degree at most $2k$.
For each of the three models, choosing general distinct smooth
evaluation points gives an MDS code and an MDS square, by the
general-position argument in the proof of Corollary~\ref{cor:hilbertobstruction}.
Since $n>2k$, every quadric through the marked points vanishes on the
entire curve (by the degree bound on the pullback, or the section degree
on the smooth model). Theorem~\ref{th:inverse} identifies the curve with
the integral genus-one hull. The first parametrization identifies $0$ and
$\infty$, with two distinct tangent directions, so the singularity
is a node; the second has completed local ring $K[[u^2,u^3]]$ at
infinity, hence a cusp. This gives all three integral types with
square distance $n-2k+1$.

To obtain the other distance for each integral type $E$, put
$\mathcal L=\mathcal O_E(1)$ and use additive notation for its powers.
The complete quadratic series has
rank $2k$ by Corollary~\ref{cor:hull-hilbert} and Riemann--Roch.
A general divisor $B\in|2\mathcal L|$ is reduced and lies in the smooth
locus: sections vanishing at a singular point or to order two at a
smooth point form proper incidence loci, using separation of length-two
subschemes as in Theorem~\ref{th:BP-projection}.
If $k$ of its points lie in a hyperplane, they exhaust its degree-$k$
Cartier section, and $B$ is a sum of two divisors in $|\mathcal L|$. Such sums have dimension at most
$2(k-1)<2k-1=\dim|2\mathcal L|$. Hence $B$ is an arc of $2k$ points.
Extend it to an arc of $n$ smooth points by successively avoiding the
finitely many hyperplanes spanned by $k-1$ points already chosen.
Now $n>2k$ gives $I_2(X)=I_2(E)$ and square rank $2k$. Every
nonzero quadratic section has at most $2k$ distinct zeros on $E$;
thus the square distance is at least $n-2k\ge3$. Theorem~\ref{th:inverse}
identifies the hull with $E$, and Corollary~\ref{cor:all-length} gives
square distance $n-2k$, since $B$ is a reduced quadric section.
\end{proof}

\subsection{The length \texorpdfstring{$2k+3$}{2k+3} is necessary}
\begin{proposition}\label{prop:length-sharp}
For every $k\ge5$ and every prime $p$, there is an $[2k+2,k]$ MDS code over a finite field of characteristic $p$ whose square is an $[2k+2,2k,3]$ MDS code and whose quadratic hull is the reduced scheme consisting of its $2k+2$ projective columns.
\end{proposition}
\begin{proof}
Eisenbud, Green, and Harris~\cite[p.~189]{EGH} use quadric sections of curves to show that length bounds are sharp. We take a genus-two curve and choose a section for which the code and its square are both MDS.
Over $K=\overline{\F}_p$, take a smooth projective curve $G$ of genus two and a line bundle $L$ of degree $k+1$. We write line bundles additively in this proof.
The complete linear system $|L|$ embeds $G$ in $\PP^{k-1}$. The multiplication map $\operatorname{Sym}^2 H^0(L)\to H^0(2L)$ is surjective, and the homogeneous ideal of $G$ is generated by quadrics. The required normal generation and quadratic generation theorems,
due respectively to Mumford and Saint-Donat, hold at degrees
$2g+1$ and $2g+2$ in arbitrary characteristic; see
Mumford~\cite{Mumford}, Saint-Donat~\cite{SD}, and
Homma~\cite[p.~31, (A)(0)--(1)]{Homma}.

Riemann--Roch gives $\dim|2L|=2k$. For a fixed $p_0\in G$, the members containing $2p_0$ form a subsystem of dimension $2k-2$. Varying $p_0$ gives a family of dimension at most $2k-1$, so a general $Z\in|2L|$ consists of $2k+2$ distinct points. If a subdivisor $T\le Z$ of degree $k$ lies in a hyperplane, then the degree-one line bundle $L-T$ has a section, and hence $L-T\sim p_0$ for some $p_0\in G$. Thus
\[
       T\in |L-p_0|,\qquad Z-T\in |L+p_0|.
\]
Such divisors $Z$ form a family of dimension at most $1+(k-2)+k=2k-1$. A general $Z$ is therefore an arc, and its code $C$ is MDS.

Surjectivity of the multiplication map gives a quadric $f$ cutting out $Z$ on $G$. Since $2L-Z\sim0$, we have $I_2(Z)=I_2(G)\oplus Kf$. The ideal of $G$ is generated by quadrics, so the quadratic hull of $Z$ equals $Z$ as a scheme. Moreover, $h_Z(2)=h^0(2L)-1=2k$.

To check the MDS property for the square, consider two distinct points $u,v\in Z$. Riemann--Roch gives $h^0(u+v)>1$ precisely when $u+v$ is canonical. The divisors in $|2L|$ containing such a pair are parametrized by $|K_G|\times|2L-K_G|$, of dimension $1+(2k-2)<2k$. Thus we may also require $h^0(u+v)=1$ for every pair of distinct points of $Z$. Quadratic evaluation on $Z-u-v$ then has rank
\[
 h^0(2L)-h^0(2L-Z+u+v)=2k+1-h^0(u+v)=2k.
\]
Every $2k$ columns of the square code are independent, so it is MDS with parameters $[2k+2,2k,3]$.
Each excluded family has closure of dimension at most $2k-1$ in
$|2L|\simeq\PP^{2k}$. Their finite union is proper, so all three
conditions can be imposed simultaneously. The nonempty open set of
admissible sections has a $K$-point. The equations of the embedding and the coordinates of the marked points involve only finitely many elements of $\overline{\F}_p$, so the entire configuration is defined over a finite extension of $\F_p$.
\end{proof}

\section{Conclusion}
The classification at quadratic rank $2k$ extends Castelnuovo
rigidity by one dimension: the hull is always geometrically reduced,
its possible square distances are exactly $1,2,n-2k,n-2k+1$, and
square distance at least three characterizes the integral genus-one
type. Equivalently, after finite scalar extension the code is a
subcode of a genus-at-most-one AG code of dimension at most $k+1$.
This yields a bounded-dimension answer to Couvreur's Question~1 and
an exact answer to Question~2 within the stated MDS class.

The same classification gives a sharp correction to the Ball--Pepe
conjecture: geometric connectedness is equivalent to the universal
projection property, or to the corresponding bound on all
four-dimensional shortenings. Disconnected hulls have at least
$\binom{n-3}{k-5}$ failing marked centers. At higher ranks even maximal
square distance and the full Hilbert function of a reduced, connected,
ACM quadratic hull do not detect integrality. The first separating
degree in our constructions is $\gamma+1$, suggesting that the
relations among quadratic generators and higher multiplication maps
are natural additional invariants for inverse theorems.

\section*{Funding}
This work was supported by the National Natural Science Foundation of
China (grant numbers 12571003 and 12501006) and the Basic and Applied
Basic Research Foundation of Guangdong Province (grant number
2024A1515010589).

\section*{Declarations}
During the preparation and revision of this manuscript,
generative AI tools were used to assist with literature searches,
comparisons with related work, exploration and refinement
of proof strategies, construction of examples, and revision
of the exposition. The authors have independently reviewed
and verified the mathematical statements, proofs, and
references. The authors assume responsibility for all content.

\end{document}